\documentclass[final,5p,times,twocolumn,authoryear]{elsarticle}
\ifdefined\pdfobjcompresslevel
\fi

\usepackage{amsmath,amssymb}
\usepackage{booktabs}
\usepackage{multirow}
\usepackage{graphicx}
\usepackage{subcaption}
\usepackage{url}
\usepackage{graphicx}
\usepackage[hidelinks]{hyperref}
\usepackage{lastpage}

\usepackage{fancyhdr}
\usepackage{refcount}

\makeatletter
\newif\ifbaselinefnemitted
\baselinefnemittedfalse
\newcommand{\emitbaselinefootnotes}{%
  \ifbaselinefnemitted\else
    \ifx\@captype\@undefined
      \ifcsname r@tab:baseline_methods\endcsname
        \edef\@tabpage{\getpagerefnumber{tab:baseline_methods}}%
        \ifnum\value{page}=\@tabpage\relax
          \global\baselinefnemittedtrue
          \footnotetext[1]{\url{https://github.com/ANTsX/ANTsPy}}%
          \footnotetext[2]{\url{https://github.com/SimpleITK/SimpleITK}}%
          \footnotetext[3]{\url{https://github.com/voxelmorph/voxelmorph}}%
          \footnotetext[4]{\url{https://github.com/xi-jia/Fourier-Net}}%
          \footnotetext[5]{\url{https://github.com/junyuchen245/TransMorph_Transformer_for_Medical_Image_Registration}}%
          \footnotetext[6]{\url{https://github.com/Solemoon/XMorpher}}%
          \footnotetext[7]{\url{https://github.com/shayankebriti/FractMorph}}%
          \footnotetext[8]{\url{https://github.com/Guo-Stone/MambaMorph}}%
          \footnotetext[9]{\url{https://github.com/ziyangwang007/VMambaMorph}}%
        \fi
      \fi
    \fi
  \fi
}
\AddToHook{para/begin}{\emitbaselinefootnotes}
\makeatother

\journal{Medical Image Analysis}

\newcommand{\runningtitle}{TAMCAR-Morph: A Temporal-Context-Aware Mamba-Based Framework for Deformable Cardiac MRI Registration}
\newcommand{\runningauthors}{M. Saberian et al.}

\fancypagestyle{style}{%
  \fancyhf{}%
  \fancyhead[C]{\footnotesize \runningtitle}%
  \fancyfoot[L]{\footnotesize \runningauthors: Preprint}%
  \fancyfoot[R]{\footnotesize Page \thepage\ of \pageref{LastPage}}%
}

\fancypagestyle{firstpage}{%
  \fancyhf{}%
  \fancyhead[C]{}%
  \fancyfoot[L]{\footnotesize \runningauthors: Preprint}%
  \fancyfoot[R]{\footnotesize Page \thepage\ of \pageref{LastPage}}%
}
\fancypagestyle{pprintTitle}{%
  \fancyhf{}%
  \fancyhead[C]{}%
  \fancyfoot[L]{\footnotesize \runningauthors: Preprint}%
  \fancyfoot[R]{\footnotesize Page \thepage\ of \pageref{LastPage}}%
}

\usepackage{titlesec}

\titleformat{\section}
  {\normalfont\fontsize{12}{14}\selectfont\bfseries}
  {\thesection.}
  {0.8em}
  {}

\titleformat{\subsection}
  {\normalfont\fontsize{11}{13}\selectfont\bfseries}
  {\thesubsection}
  {0.8em}
  {}

\titleformat{\subsubsection}
  {\normalfont\fontsize{10}{12}\selectfont\bfseries\itshape}
  {\thesubsubsection}
  {0.8em}
  {}

\makeatletter
\def\@title{\noindent\raggedright\Large
TAMCAR-Morph: A Temporal-Context-Aware Mamba-Based Framework for Deformable Cardiac MRI Registration
}
\makeatother

\makeatletter

\newcommand{\equalmark}{%
  \def\@fnmark{1}%
}

\renewcommand{\printFirstPageNotes}{%
  \iflongmktitle
    \let\columnwidth=\textwidth
  \fi
  \ifdoubleblind
  \else
    \ifx\@tnotes\@empty\else\@tnotes\fi
    \ifx\@cornotes\@empty\else\@cornotes\fi
    \ifx\@nonumnotes\@empty\else\@nonumnotes\fi
    \ifx\@elseads\@empty\relax\else
      \let\thefootnote\relax
      \footnotetext{%
        \ifnum\theead=1\relax
          \textit{Email address:\space}%
        \else
          \textit{Email addresses:\space}%
        \fi
        \@elseads
      }%
    \fi
    \ifx\@elsuads\@empty\relax\else
      \let\thefootnote\relax
      \footnotetext{\textit{URL:\space}\@elsuads}%
    \fi
  \fi
  \ifx\@fnotes\@empty\else\@fnotes\fi
  \iflongmktitle
    \if@twocolumn
      \let\columnwidth=\Columnwidth
    \fi
  \fi
}

\makeatother
\begin{document}

\pagestyle{style}

\begin{frontmatter}

\author[inst1]{Milad Saberian}

\author[inst1]{Pedram Yazdipoor\equalmark}

\author[inst1]{Shayan Kebriti\equalmark}

\author[inst2]{Shahabedin Nabavi\corref{cor1}}

\author[inst2]{Ali Gooya}

\cortext[cor1]{%
Corresponding author. E-mail: %
\mbox{\href{mailto:Shahabedin.nabavi@glasgow.ac.uk}{Shahabedin.nabavi@glasgow.ac.uk}}%
}

\nonumnote{%
\textsuperscript{1} These authors contributed equally to this work.
}

{
  \address[inst1]{Independent Researcher}
}

\affiliation[inst2]{
  organization={School of Computing Science, University of Glasgow},
  city={Glasgow},
  country={UK}
}

\begin{abstract}
Estimating deformation fields for cardiac MRI registration is a non-trivial task, as the complex dynamics of the cardiac cycle induce significant variations in both the shape and position of anatomical structures. However, conventional registration approaches often rely on fixed and moving image pairs, overlooking temporal information from neighboring cardiac volumes. We propose TAMCAR-Morph, a spatio-temporal framework for 3D deformable cardiac image registration that leverages neighboring volumes around end-diastole (ED) and end-systole (ES). The proposed framework employs a Mamba-based spatial encoder to model long-range spatial dependencies and a Bidirectional Temporal Mamba Fusion (BTMF) module to capture temporal dependencies in the feature space, leveraging Mamba’s linear computational complexity with respect to input sequence length. BTMF enables bidirectional temporal processing of spatially corresponding features from neighboring volumes to enrich the ED and ES representations with temporal context, while Delta Encoding, defined as the normalized difference between these temporally contextualized representations, provides the decoder with a complementary signal. Experiments on the ACDC cardiac MRI dataset show that TAMCAR-Morph achieves a Dice Similarity Coefficient (DSC) of 76.47\% and a 95th percentile Hausdorff distance (HD95) of 7.88 mm, the highest DSC among evaluated methods. Furthermore, on the M\&Ms cardiac MRI dataset, TAMCAR-Morph achieves a DSC of 72.47\% and an HD95 of 10.16 mm, ranking first in both metrics; TAMCAR-Morph-Light ranks second in both metrics with significantly fewer parameters. Overall, these results demonstrate that integrating spatial modeling, temporal context, and feature discrepancies enables more accurate and anatomically consistent deformation field estimation. The source code is available at \url{https://github.com/miladsaberian/TAMCAR-Morph}.
\end{abstract}


\end{frontmatter}

\section{Introduction}

Medical images of the same anatomical structure acquired at different time points or under different imaging conditions are often represented in different spatial configurations, with variations in position, orientation, and shape \citep{zou2022review}. Medical image registration addresses these differences by establishing spatial correspondence between anatomical structures across images. Depending on the nature of the misalignment, registration can be performed using rigid, affine, or deformable transformations. While rigid and affine models describe the spatial relationship between images globally, deformable image registration (DIR) can represent deformations that differ across the image domain. This flexibility makes DIR particularly suitable for modeling local geometric variations in dynamic anatomical structures such as the heart \citep{chen2025}. In cardiac imaging, image registration supports a range of applications, including assessing cardiac function in diagnostic and therapeutic contexts, quantifying cardiac indices through anatomical segmentation, and mitigating motion-related effects in cardiac images \citep{makela2002,khalil2018}.

A fundamental challenge in deformable registration of 3D cardiac MRI is the ill-posed nature of deformation estimation; that is, the information available in the images alone may not be sufficient to uniquely determine the deformation \citep{sotiras2013}. In cardiac imaging, substantial anatomical changes occur over the course of the cardiac cycle, and examining these changes across multiple time points can provide information beyond the spatial configuration captured in a single image \citep{sotiras2013}. Nevertheless, conventional learning-based registration is typically formulated using a pair of fixed and moving images \citep{chen2025}. Under such a pairwise formulation, the relationship of each image to the temporal evolution of cardiac motion beyond the selected pair is not incorporated into deformation estimation \citep{zakeri2023}. Therefore, incorporating multiple volumes, particularly those surrounding the target time point, can provide complementary temporal context for modeling cardiac deformation \citep{zakeri2023,yin2025}.

To leverage such temporal context, dependencies across the cardiac sequence need to be effectively modeled. Although convolutional neural networks are highly effective at extracting local features, the inherent locality of convolution limits their ability to capture relationships between distant regions. Transformers alleviate this limitation through self-attention, but the computational cost of self-attention grows quadratically with sequence length \citep{li2023transformers}. In contrast, Mamba enables long-range dependency modeling while maintaining a computational complexity that grows linearly with the input sequence length \citep{gu2023mamba}. These characteristics motivate adopting Mamba to efficiently model temporal dependencies across sequential feature representations.

Motivated by these considerations, we propose a spatio-temporal framework for 3D deformable cardiac MRI registration that uses volumes surrounding end-diastole (ED) and end-systole (ES) to provide temporal context. In this framework, spatial features extracted from consecutive volumes are temporally modeled and subsequently used to estimate the deformation field between ED and ES. The main contributions of this work are summarized as follows:
\begin{itemize}
\setlength{\itemsep}{0pt} \setlength{\parskip}{0pt}
    \item We propose a spatio-temporal framework for 3D deformable cardiac MRI registration that incorporates neighboring volumes around both ED and ES, allowing temporal context from both target time points to contribute to deformation estimation.
    \item We design a Bidirectional Temporal Mamba Fusion (BTMF) module to model temporal information in the feature space. The module organizes deep features in a temporal-first manner, enabling features at corresponding spatial locations across consecutive volumes to be processed bidirectionally and enriching the ED and ES representations with information from their surrounding volumes.
    \item We incorporate the normalized difference between the temporally contextualized ED and ES representations as complementary information for deformation estimation. The resulting $\delta$ signal is provided to the decoder together with the ED and ES representations, explicitly exposing the decoder to their feature discrepancy when estimating the deformation field.
    \item Extensive experiments demonstrate the efficacy of the proposed framework, which achieves superior registration accuracy while maintaining physically plausible deformation fields compared with state-of-the-art approaches.
\end{itemize}
The remainder of this paper is organized as follows. Section~2 reviews the related work. Section~3 presents the proposed methodology. Section~4 presents the quantitative and qualitative results. Section~5 discusses the main findings. Finally, Section~6 concludes the paper and outlines potential directions for future work.

\section{Related Work}
\subsection{Traditional Methods}

Classical deformable registration methods differ in how they model and estimate the spatial transformation. In this section, we review B-spline free-form deformation, the optical-flow-based Demons algorithm, and the diffeomorphic SyN framework. \citet{rueckert1999nonrigid} proposed a B-spline free-form deformation registration method that proceeds in two stages: global affine alignment and nonrigid B-spline deformation. The affine stage accounts for translation, rotation, scaling, and shear to achieve an initial overall alignment between the images. In the nonrigid stage, a mesh of control points is defined over the image domain, and the displacement vectors of these points are estimated by minimizing an objective function that balances image similarity and deformation smoothness. The displacement at other spatial locations is then determined from a weighted combination of the neighboring control-point displacements, with the contribution of each neighboring control point determined by the corresponding B-spline basis weights. The Demons algorithm, introduced by \citet{thirion1998image}, is a non-rigid registration method that progressively estimates a dense displacement field. At each iteration, it estimates a displacement update using the local intensity mismatch between the fixed image and the currently warped moving image, together with the gradient of the fixed image. It then combines this update with the field obtained from previous iterations and regularizes the result using a Gaussian filter. Although computationally efficient, the standard formulation applies regularization uniformly across the image. Consequently, it may smooth over local variations in deformation near image edges~\citep{cahill2009demon}. The SyN framework formulates registration as a symmetric process and progressively deforms both images toward a common intermediate space~\citep{avants2008symmetric}. At each iteration, SyN computes the gradients of the local cross-correlation (CC) metric between the deformed images with respect to the current mappings and uses them as registration forces. It regularizes these forces to produce smooth velocity fields and then integrates them to update the diffeomorphic mappings along the two half-paths. The algorithm repeatedly refines both mappings according to the residual mismatch between the images. Finally, it composes one half-path mapping with the inverse of the other to obtain the full transformation between the images. Overall, these classical methods independently estimate the spatial transformation for each new image pair through an iterative process. This process can impose a considerable computational burden and limit their use when speed or throughput is critical.

\subsection{CNN-based Methods}

Deep learning-based deformable image registration was initially dominated by convolutional neural network (CNN) architectures due to their strong capability in learning local spatial representations. Among these approaches, VoxelMorph \citep{balakrishnan2019voxelmorph} introduced a U-Net-like convolutional framework for deformable image registration that supports unsupervised training with optional segmentation-guided supervision. It achieved registration accuracy comparable to conventional optimization-based methods while significantly reducing inference time, laying the foundation for subsequent learning-based registration models. Building upon this paradigm, CycleMorph \citep{kim2021cyclemorph} adopted a similar encoder--decoder architecture but jointly learned forward and backward transformations between image pairs. By reconstructing the original images through bidirectional warping, the model enforced cycle consistency, encouraging stable and approximately invertible deformations in an unsupervised manner. While most U-Net-based registration methods rely on a learnable decoder to estimate dense displacement fields, Fourier-Net \citep{jia2023fouriernet} proposed a more efficient Fourier-based reconstruction strategy. A convolutional encoder first predicts a low-dimensional spatial representation of the deformation field, which is transformed into a compact band-limited Fourier representation through a deterministic discrete Fourier transform (DFT) layer. The decoder then reconstructs the full-resolution displacement field by zero-padding the low-frequency Fourier coefficients and applying an inverse DFT. This design substantially reduces model complexity and computational cost while naturally promoting smooth deformations. Nevertheless, its reliance on a band-limited representation may limit its ability to model highly localized or fine-scale deformations.

WarpPINN \citep{lopez2023warppinn} takes a fundamentally different approach by estimating the deformation field through a coordinate-based fully connected neural network. In its Fourier-feature formulation, spatial coordinates are first embedded into a higher-dimensional space using random Gaussian projections followed by sinusoidal mappings, enabling the network to represent high-frequency spatial variations more effectively. Furthermore, to account for the nearly incompressible behavior of cardiac tissue, a physics-informed regularization term penalizes unrealistic volumetric changes during deformation. However, a major limitation of WarpPINN is its poor generalizability, as the deformation field is optimized independently for each image pair and typically requires re-optimization for previously unseen cases.
Despite their effectiveness in capturing fine-grained local structures and spatial context, CNN-based methods are less effective at modeling long-range dependencies and global anatomical relationships.

\subsection{Transformer-based Methods}

Transformer-based registration methods have gained increasing attention for their ability to capture long-range spatial dependencies through self-attention mechanisms, often in combination with CNNs to exploit both global and local feature representations. Among the earliest works, \citet{chen2021vitvnet} introduced ViT-V-Net, a hybrid architecture combining V-Net and Vision Transformer for unsupervised medical image registration. The model exploits convolutional layers to capture local features and a Transformer encoder to model long-range dependencies, reporting improved performance compared with SyN, NiftyReg, and VoxelMorph.

\citet{chen2022transmorph} subsequently proposed TransMorph, incorporating a Swin Transformer within the encoder. In this architecture, self-attention is computed within local windows, while shifted-window partitioning facilitates information exchange across neighboring regions. Patch merging further enables hierarchical feature representations at multiple spatial resolutions. The extracted features are processed by a convolutional decoder to estimate a dense displacement field. Although ViT-V-Net has approximately twice as many parameters as TransMorph, the reported results indicate superior registration performance for TransMorph.

Unlike prior Transformer-based DIR models that mainly use self-attention to enrich intra-image feature representations, \citet{song2022crossmodal} introduced Attention-Reg, a dual-branch framework for multi-modal registration in which a cross-modal attention module is employed to model correspondences between features extracted separately from the fixed and moving images. XMorpher \citep{shi2022xmorpher} further extends the use of cross-attention in deformable image registration by embedding it at multiple stages of a dual U-shaped Transformer-based backbone. This design enables interactions between fixed and moving image representations across different feature levels, with experimental results demonstrating improved registration performance compared with several existing methods. Whereas XMorpher primarily relies on cross-attention for interactions between the moving and fixed image streams, TransMatch \citep{chen2024transmatch} additionally incorporates local-window self-attention to enhance feature extraction within each image and local-window cross-attention across multiple encoder stages. This local-window formulation reduces the computational complexity associated with global attention mechanisms. The extracted features are subsequently processed by a convolutional decoder to predict the deformation field. Building upon recent advances in attention-based correspondence learning, FractMorph \citep{kebriti2025fractmorph} extends the feature extraction process through a multi-domain strategy. Rather than relying on a single spatial or frequency domain, it incorporates fractional Fourier transform (FrFT)-based branches into the Transformer architecture to extract features from multiple representation domains. Cross-attention is then applied to these features to establish correspondences between the fixed and moving images, while a lightweight U-Net estimates the deformation field from the resulting  features. This design highlights the potential of combining spectral–spatial feature modeling with attention mechanisms for improving registration accuracy.
Nevertheless, standard global self-attention enables Transformer-based methods to capture long-range dependencies and global context at the cost of computational and memory requirements that grow quadratically with the number of tokens, thereby limiting their scalability, particularly in high-resolution 3D image registration.

\begin{figure*}[!t]
    \centering
    \includegraphics[width=0.98\textwidth]{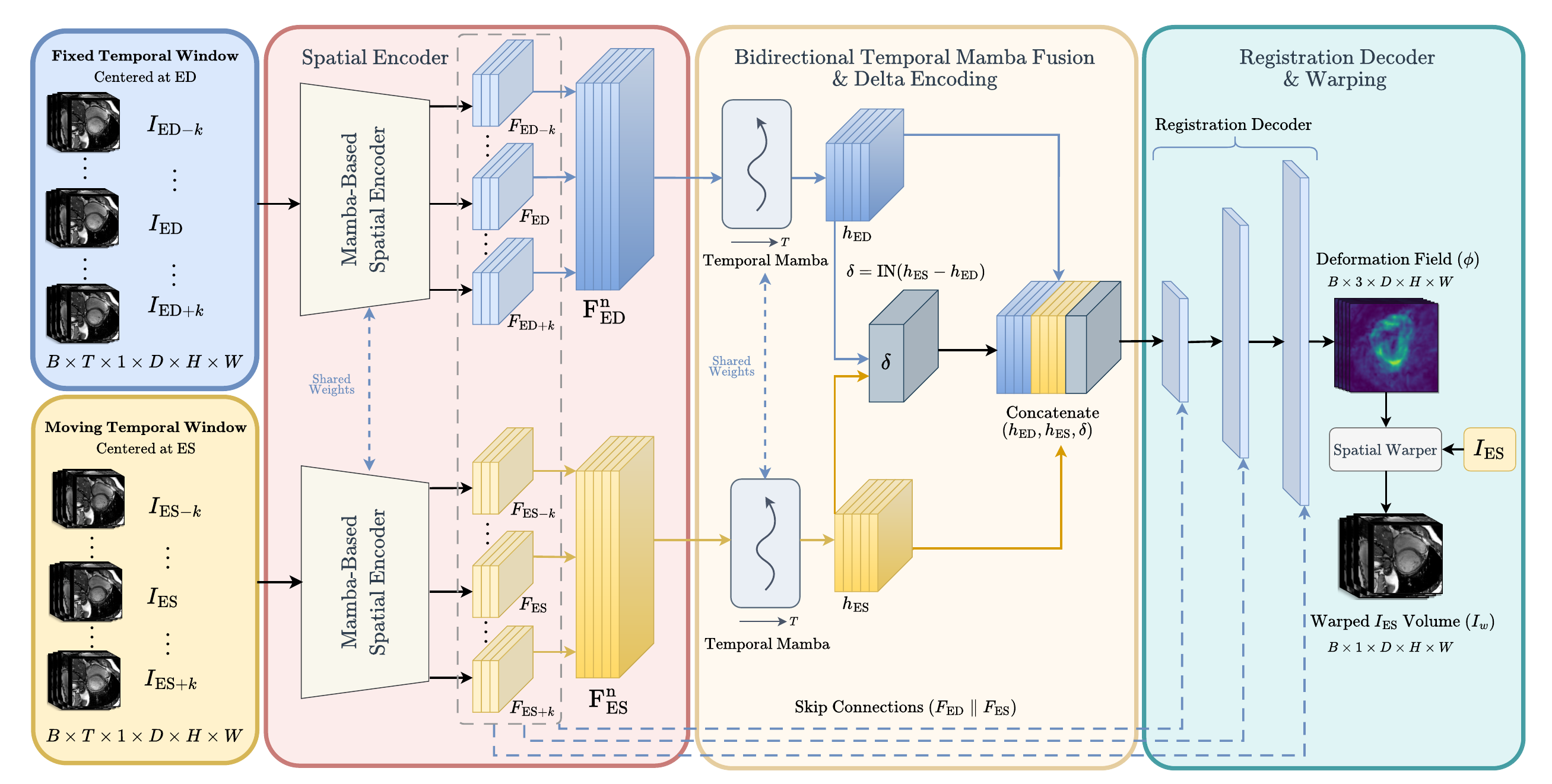}
    \caption{Overview of the proposed TAMCAR-Morph framework.
Temporal windows centered on the ED and ES volumes are independently processed by a shared Mamba-based spatial encoder to extract hierarchical spatial features.
At the bottleneck, the deepest feature sequences are arranged in a temporal-first order and fused through the proposed Bidirectional Temporal Mamba Fusion (BTMF) module.
The resulting temporally contextualized deepest features are combined with the spatial features of the central ED and ES volumes retained from the three shallower encoder levels, forming multi-scale feature hierarchies.
These hierarchies, together with the normalized feature difference $\delta$, are passed to the registration decoder to estimate the deformation field, which is used to warp the central ES volume toward the central ED volume.}
     \label{fig:framework_overview}
\end{figure*}

\subsection{Mamba-based Methods}

Recently, state-space models have emerged as efficient alternatives to Transformer-based architectures. Among them, Mamba~\citep{gu2023mamba} recursively compresses contextual information from preceding tokens into a hidden state and uses a selective mechanism to model long-range dependencies, with computational complexity that scales linearly with the input sequence length. Due to its computational efficiency and strong sequence-modeling capability, Mamba has attracted considerable research interest and inspired several variants for image processing and medical image registration. Building on Mamba,~\citet{zhu2024visionmamba} introduce Vision Mamba for image processing. The method first converts an image into a sequence of patches and then processes the sequence along two independent scanning paths with separate scan parameters and opposite directions. It subsequently merges the outputs of the two paths. This design alleviates the directional limitation of Mamba and enables the model to exploit contextual information from both directions of the sequence. Following the introduction of Vision Mamba, VideoMamba~\citep{Li2024VideoMamba} was proposed to extend state-space models to video understanding. In this framework, the input video is first transformed into non-overlapping spatio-temporal patch tokens using a 3D convolution. Given the sequential nature of Mamba, several scanning strategies are then explored to arrange the resulting tokens into a sequence, including Spatial-First and Temporal-First schemes. These strategies determine the order in which spatial and temporal information is processed by the Mamba blocks. VMamba~\citep{liu2024vmamba} enables Mamba-based modeling of visual data. The proposed Visual State-Space (VSS) blocks integrate a two-dimensional Selective Scan (SS2D) module that processes image features along four independent scanning paths. Its hierarchical architecture progressively reduces the spatial resolution of the features, enabling the extraction of multi-scale representations for different vision tasks.

MambaMorph~\citep{guo2024mambamorph} introduces Mamba into deformable multimodal image registration. MambaMorph retains the multi-stage encoder--decoder architecture of TransMorph while employing Mamba blocks to model long-range dependencies in the encoder. It also incorporates a shallow U-Net-based feature extractor before the registration network to reduce appearance discrepancies between the two modalities and provide more discriminative features for spatial correspondence estimation. Experimental results show that MambaMorph achieves higher registration accuracy than TransMorph on the evaluated dataset. VMambaMorph~\citep{wang2024vmambamorph} adapts Visual State-Space (VSS) blocks for three-dimensional volumetric feature modeling and integrates them into a U-shaped registration network. It employs a recursive registration strategy that iteratively estimates and composes residual deformation fields to refine the alignment. According to the reported results, VMambaMorph achieves higher registration accuracy than MambaMorph.

GMMorph~\citep{lin2025gmmorph} is a symmetric dual-branch framework for 3D medical image registration that integrates Mamba into the feature extraction stage to model long-range dependencies. The framework further introduces a dynamic matching mechanism that learns offsets to align corresponding features between the input images, while a consistency loss regularizes the deformation fields estimated by the two branches. HCMReg~\citep{kuang2026hcmreg} processes the fixed and moving images through two feature streams, with shared weights used in the encoder. It combines Mamba with convolution in the encoder, employing bidirectional scanning to extract feature representations at multiple resolutions. The decoder uses a hierarchical coarse-to-fine strategy to combine features from different scales and estimate the deformation field. To enhance feature interaction, it uses the Selective Scan parameters generated from one stream to scan the features of the other stream. Existing Mamba-based registration methods primarily employ Mamba to model spatial representations or feature interactions between fixed and moving image pairs. However, they are not designed to exploit temporal information available in image sequences. This limitation motivates the proposed framework, which incorporates temporal contextual information from both the fixed and moving image sequences for 3D deformable cardiac MRI registration.

\section{Methodology}

\subsection{Preliminaries}

State-space models, inspired by dynamical system modeling, map an input sequence 
$\mathbf{x}=(x_1,x_2,\ldots,x_L)$ to an output sequence 
$\mathbf{y}=(y_1,y_2,\ldots,y_L)$ through a hidden state $h(t)\in\mathbb{R}^{N}$, where $x_t,y_t\in\mathbb{R}$ and $L$ denotes the sequence length.
 The following equations describe the evolution of the hidden state in continuous time and its mapping to the output:
\begin{equation}
\begin{aligned}
h'(t) &= Ah(t)+Bx(t),\\
y(t) &= Ch(t)+Dx(t)
\end{aligned}
\label{eq:continuous_ssm}
\end{equation}
where $A\in\mathbb{R}^{N\times N}$ determines the evolution of the hidden state. The matrix $B\in\mathbb{R}^{N\times1}$ specifies how the input affects the state, while $C\in\mathbb{R}^{1\times N}$ maps the hidden state to the output. The parameter $D\in\mathbb{R}$ provides a direct path from the input to the output.
 The equations above describe state evolution in continuous time. Deep learning models process input sequences in discrete steps; therefore, the continuous system must be converted into its discrete form. Given a discretization step $\Delta>0$, the Zero-Order Hold (ZOH) method assumes that the input remains constant within each discretization interval. The following equations define the discretized system parameters:
\begin{equation}
\begin{aligned}
\bar{A} &= \exp(\Delta A),\\
\bar{B} &= (\Delta A)^{-1}
\left(\exp(\Delta A)-I\right)\Delta B
\end{aligned}
\label{eq:ssm_discretization}
\end{equation}
where $\bar{A}\in\mathbb{R}^{N\times N}$ and 
$\bar{B}\in\mathbb{R}^{N\times1}$ denote the discretized parameters corresponding to the system dynamics.
 Using these discretized parameters, Eq.~\eqref{eq:continuous_ssm} can be written as:
\begin{equation}
\begin{aligned}
h_t &= \bar{A}h_{t-1}+\bar{B}x_t,\\
y_t &= Ch_t+Dx_t
\end{aligned}
\label{eq:discrete_ssm}
\end{equation}

In Mamba \citep{gu2023mamba}, the selective mechanism makes $B$, $C$, and $\Delta$ dependent on the input, allowing the state-space dynamics to vary with the content of the sequence. Thus, the contribution of each input to the hidden state and its mapping to the output can change across sequence positions. Unlike self-attention in Transformers, Mamba does not explicitly construct pairwise interactions between all sequence elements. Instead, sequential updates of the hidden state model dependencies between sequence elements. This formulation yields computational complexity that scales linearly with the input sequence length $L$, i.e., $O(L)$, under fixed model dimensions, making Mamba computationally efficient for modeling long-range dependencies.
 
\subsection{Proposed Framework Overview}

   As illustrated in Fig.~\ref{fig:framework_overview}, the proposed framework performs 3D deformable cardiac MRI registration using temporal windows centered on the ED and ES volumes. In our registration setting, ED serves as the fixed (reference) volume, while ES serves as the moving volume to be registered toward ED. The architecture comprises a Siamese Mamba-based encoder inspired by SegMamba~\citep{Xing2024SegMamba} with shared weights, a Mamba-based bidirectional temporal fusion module applied to the ED and ES feature sequences at the bottleneck, and a convolutional registration decoder. We implemented two model variants, Main and Light, which share the same overall architecture but differ in feature-channel dimensionality. The decoder combines the multi-scale spatial features extracted from the central ED and ES volumes with the temporal representations derived from their corresponding image sequences to predict the dense 3D displacement field $\phi$. Finally, a 3D warping function applies the predicted displacement field to the central ES volume and produces the registered image $I_w$, with the aim of aligning it with the central ED volume.
 
\subsection{Mamba-based Spatial Encoder}

\begin{figure*}[!t]
    \centering
    \includegraphics[width=0.7\textwidth]{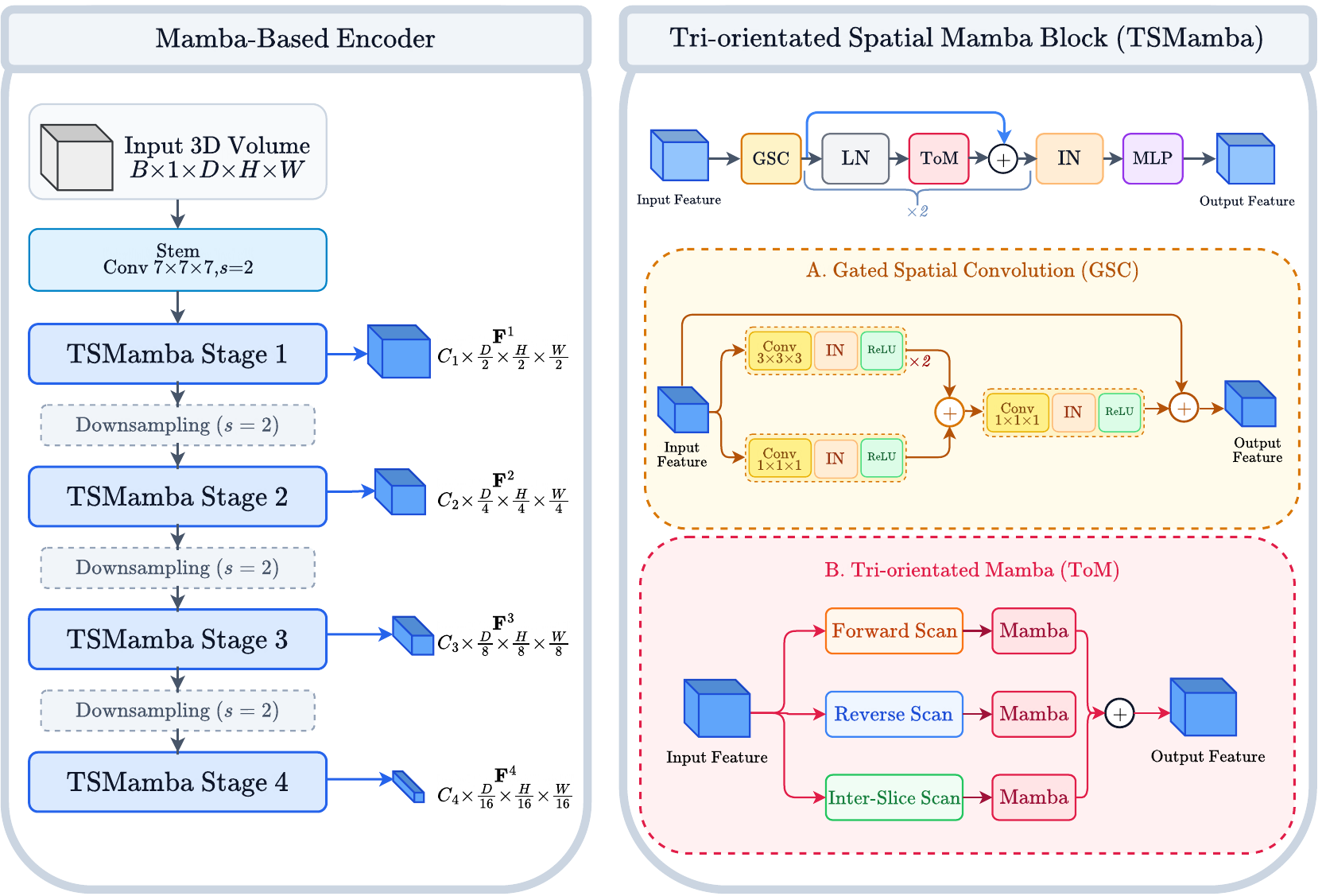}
    \caption{Architecture of the Mamba-based spatial encoder, showing its hierarchical encoder stages and the Tri-orientated Spatial Mamba (TSMamba) block.}
     \label{fig:segmamba_encoder}
\end{figure*}
The proposed framework employs a Mamba-based encoder inspired by SegMamba~\citep{Xing2024SegMamba} to construct hierarchical multi-scale representations of the input 3D volumes, as shown in Fig.~\ref{fig:segmamba_encoder}. The encoder is applied independently to each volume in the temporal windows centered on the ED and ES volumes using shared weights. It is organized into four resolution levels, comprising Tri-orientated Spatial Mamba (TSMamba) modules interleaved with downsampling layers. As the network progresses toward deeper stages, the spatial resolution is progressively reduced while the channel dimensionality is increased, enabling the encoder to capture feature representations at multiple levels of abstraction.
At the beginning of the encoder, a stem layer employs a 3D convolution with a kernel size of 7 and a stride of 2 to extract the initial feature maps and reduce the spatial resolution of the input volume by a factor of two. The stem output is directly fed into the first TSMamba module. Three downsampling layers are subsequently placed between the four TSMamba stages. Each downsampling layer uses a 3D convolution with a kernel size of 2 and a stride of 2, halving the spatial dimensions of the feature maps while simultaneously increasing the number of feature channels. Accordingly, the hierarchical encoder consists of the stem layer followed by the first TSMamba module and three successive downsampling--TSM stages.
At each resolution level, the TSMamba module refines the feature representation by jointly modeling local spatial interactions and long-range dependencies. Following the SegMamba design, each TSMamba stage in our encoder has a depth of two and contains two consecutive Tri-orientated Mamba (ToM) layers for modeling long-range dependencies, with computational complexity scaling linearly with the input sequence length. The Main and Light encoder configurations share the same four-stage architecture and number of ToM layers per stage. The feature-channel dimensions across the four stages are [48, 96, 192, 384] in Main, whereas the Light variant uses half the number of feature channels at each stage. To capture local spatial interactions, each TSMamba module employs a Gated Spatial Convolution (GSC) module consisting of two parallel branches: a spatial branch and a pointwise branch. The spatial branch contains two consecutive 3D convolutions with a kernel size of 3, whereas the pointwise branch employs a 3D convolution with a kernel size of 1.

The convolutional operations in the GSC module are represented by a general operator, defined as follows:

\begin{equation}
\psi_{k}^{(a)}(\mathbf{X})
=
\operatorname{ReLU}
\left(
\operatorname{IN}
\left(
\operatorname{Conv3D}_{k\times k\times k}^{(a)}(\mathbf{X})
\right)
\right)
\label{eq:gsc_operator}
\end{equation}

\noindent where $\psi_k^{(a)}(\cdot)$ denotes the convolutional operator in the GSC module, $\mathbf{X}$ denotes the input feature tensor, $k$ denotes the convolution kernel size, and $a$ identifies the role of the corresponding convolutional block within the GSC module, taking values in $\{(\mathrm{sp},1),(\mathrm{sp},2),\mathrm{pw},\mathrm{fuse}\}$. The labels $(\mathrm{sp},1)$ and $(\mathrm{sp},2)$ identify the first and second convolutional blocks in the spatial branch, respectively, while $\mathrm{pw}$ and $\mathrm{fuse}$ identify the pointwise branch and the fusion block, respectively. $\operatorname{IN}$ denotes 3D instance normalization. Each convolution in the GSC module is followed by 3D instance normalization and a Rectified Linear Unit (ReLU) activation function.

The output of the spatial branch is formulated as:

\begin{equation}
\mathbf{F}_{3}
=
\psi_{3}^{(\mathrm{sp},2)}
\left(
\psi_{3}^{(\mathrm{sp},1)}(\mathbf{F})
\right)
\label{eq:gsc_spatial}
\end{equation}

\noindent where $\mathbf{F}\in\mathbb{R}^{B\times C\times D\times H\times W}$ denotes the input feature tensor, $B$ is the batch size, $C$ denotes the number of feature channels, and $D$, $H$, and $W$ represent the depth, height, and width of the 3D feature map, respectively. $\mathbf{F}_{3}$ denotes the output of the spatial branch.

The output of the pointwise branch is formulated as:

\begin{equation}
\mathbf{F}_{1}
=
\psi_{1}^{(\mathrm{pw})}(\mathbf{F})
\label{eq:gsc_pointwise}
\end{equation}

\noindent where the superscript $\mathrm{pw}$ denotes the pointwise branch, and $\mathbf{F}_{1}$ denotes its output. The two branch outputs are subsequently fused, and the residual connection is formulated as:

\begin{equation}
\mathbf{F}_{g}
=
\mathbf{F}
+
\psi_{1}^{(\mathrm{fuse})}
\left(
\mathbf{F}_{3}+\mathbf{F}_{1}
\right)
\label{eq:gsc_fusion}
\end{equation}

\noindent where the superscript $\mathrm{fuse}$ denotes the final fusion block, and $\mathbf{F}_{g}$ denotes the output of the GSC module. The convolutional layers in the GSC module preserve the spatial dimensions of the feature maps through their stride and padding configurations. Moreover, the output channel dimension is maintained at $C$ throughout the module; hence, the GSC operation does not alter the shape of its input feature tensor. Finally, the addition of $\mathbf{F}$ to the fused branch output forms the residual connection of the GSC module.

A shared input projection is first applied to the input sequence to obtain the projected representation:

\begin{equation}
\mathbf{U}
=
\mathcal{P}_{\mathrm{in}}(\mathbf{X})
\label{eq:tom_input_projection}
\end{equation}

\noindent where $\mathcal{P}_{\mathrm{in}}$ denotes the shared input projection, $\mathbf{X}$ denotes the input sequence, and $\mathbf{U}$ represents the projected sequence.
The projected sequence is reordered according to each scanning orientation and independently processed by the corresponding Mamba branch:

\begin{equation}
\mathbf{Y}_{d}
=
\mathcal{M}_{d}
\left(
\mathcal{R}_{d}(\mathbf{U})
\right),
\qquad
d\in\{f,r,s\}
\label{eq:tom_direction}
\end{equation}

\begin{figure*}[!t]
    \centering
    \includegraphics[width=0.98\textwidth]{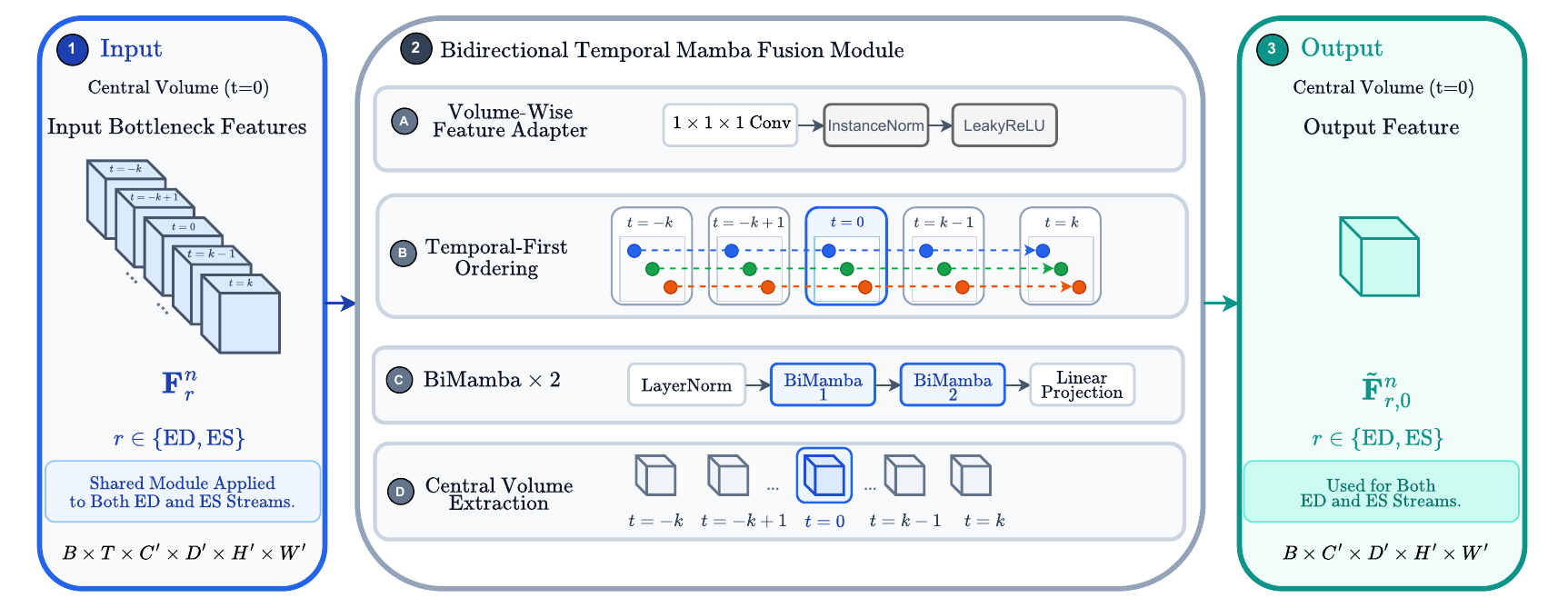}
    \caption{Architecture of the proposed shared Bidirectional Temporal Mamba Fusion (BTMF) module, showing the main processing stages from volume-wise feature adaptation and temporal-first ordering to bidirectional temporal modeling and central-volume extraction.}
     \label{fig:temporal_mamba_module}
\end{figure*}

\noindent where $\mathcal{R}_{d}$ represents the token-reordering operator that rearranges the projected sequence $\mathbf{U}$ according to orientation $d$, and $\mathcal{M}_{d}$ denotes the Mamba operation applied along the corresponding orientation. The index $d\in\{f,r,s\}$ identifies the forward, reverse, and inter-slice paths, respectively, and $\mathbf{Y}_{d}$ denotes the resulting output of the corresponding Mamba branch. Following the shared input projection, the one-dimensional convolution and selective-scan parameters are independently computed for each path, allowing the three branches to model directional dependencies using separate parameterizations.
The outputs of the three Mamba branches are then restored to their original token order and combined through element-wise summation, followed by the shared output projection. The final ToM output is obtained as:

\begin{equation}
\mathbf{Y}
=
\mathcal{P}_{\mathrm{out}}
\left(
\sum_{d\in\{f,r,s\}}
\mathcal{R}_{d}^{-1}(\mathbf{Y}_{d})
\right)
\label{eq:tom_fusion}
\end{equation}

\noindent where $\mathcal{R}_{d}^{-1}$ restores the output of each path to the original token order, $\mathcal{P}_{\mathrm{out}}$ denotes the shared output projection, and $\mathbf{Y}$ represents the final output of the ToM layer.
After the two ToM layers, the TSMamba module applies 3D instance normalization before passing the features to the multilayer perceptron (MLP) layer. Given an input feature tensor $\mathbf{F}_{\mathrm{in}}\in\mathbb{R}^{B\times C\times D\times H\times W}$, the MLP operation is formulated as:

\begin{equation}
\mathbf{F}_{\mathrm{out}}
=
\operatorname{Conv}_{1\times1\times1}^{2C\rightarrow C}
\left(
\operatorname{GELU}
\left(
\operatorname{Conv}_{1\times1\times1}^{C\rightarrow2C}
(\mathbf{F}_{\mathrm{in}})
\right)
\right)
\label{eq:channel_mlp}
\end{equation}

\noindent where $\mathbf{F}_{\mathrm{out}}$ denotes the output feature tensor of the MLP, and $\operatorname{GELU}$ denotes the Gaussian Error Linear Unit activation function. The first $1\times1\times1$ pointwise convolution expands the channel dimension from $C$ to $2C$. After applying GELU, the second $1\times1\times1$ convolution projects the expanded representation back to $C$ channels. This design facilitates nonlinear interactions across feature channels before the resulting representation is passed to the next encoder stage.

\begin{figure}[t]
    \centering
    \includegraphics[width=\linewidth]{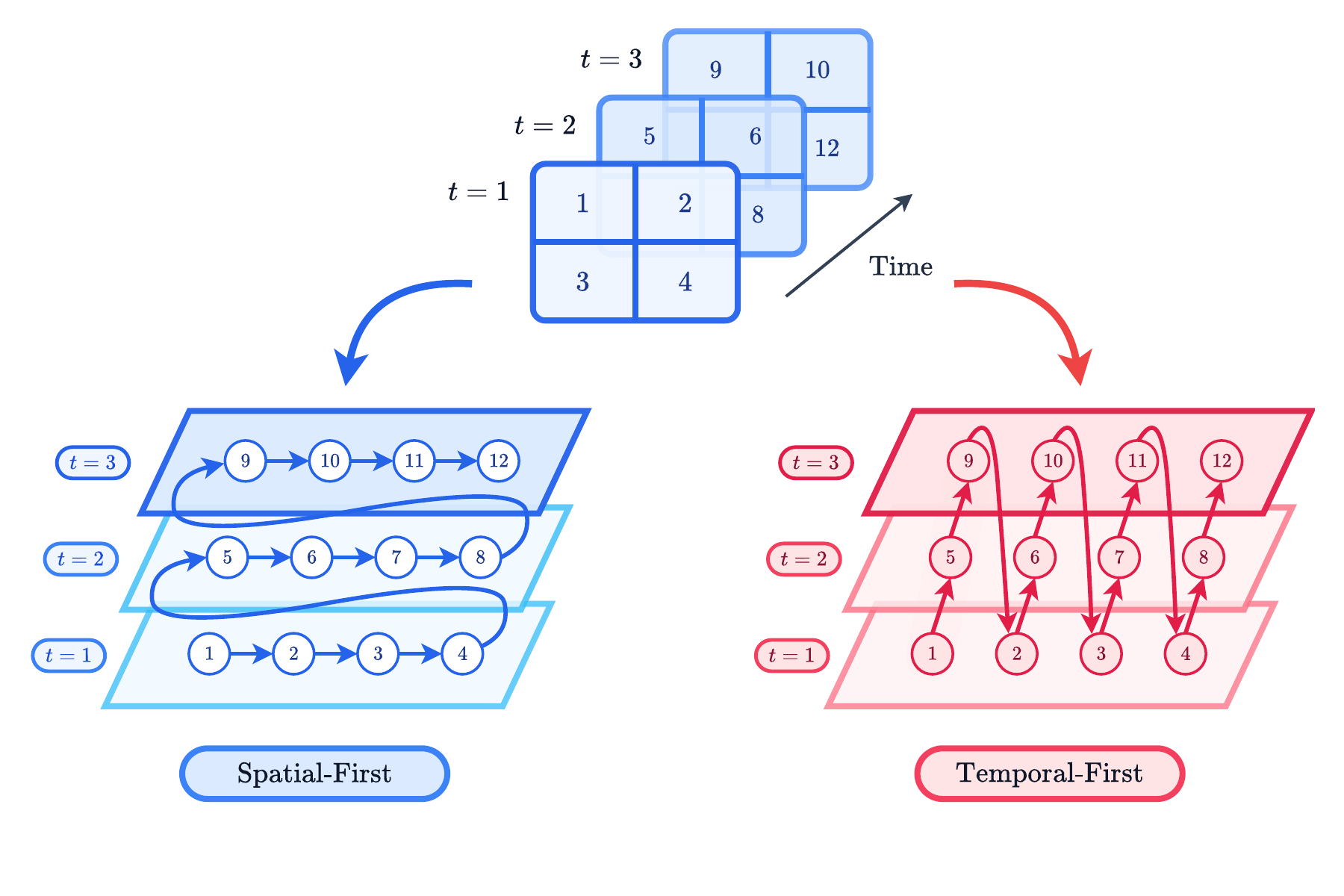}
    \caption{Illustration of Spatial-First and Temporal-First token ordering. In the Spatial-First arrangement, tokens within each volume are traversed before moving across time, whereas the Temporal-First arrangement groups corresponding spatial locations across consecutive volumes. The latter ordering is adopted in the proposed BTMF module.}
\label{fig:serialization}
\end{figure}

\begin{table*}[t]
\centering
\textbf{TABLE 1}\\
\captionsetup{justification=centering}
\caption*{Quantitative comparison with baseline registration methods on the ACDC dataset. Values are reported as mean $\pm$ standard deviation. The best and second-best results are highlighted in bold and underlined, respectively.}
\vspace{2mm}
\label{tab:acdc_comparison}
\resizebox{\textwidth}{!}{%
\begin{tabular}{llccccc}
\toprule
Method
& DSC (\%) $\uparrow$
& HD95 (mm) $\downarrow$
& $\%|J_{\phi}| \leq 0$ $\downarrow$
& $\mathrm{STD}(|J_{\phi}|)$ $\downarrow$
& Parameters
& Time (s) \\
\midrule
Initial
& 58.41 $\pm$ 11.96
& 11.54 $\pm$ 3.24
& --
& --
& --
& -- \\
\midrule
ANTs (SyN)
& 65.98 $\pm$ 12.25
& 10.72 $\pm$ 3.44
& 0.93 $\pm$ 3.01
& \textbf{0.08 $\pm$ 0.03}
& --
& 37.79 \\
Demons
& 71.23 $\pm$ 9.73
& 9.51 $\pm$ 3.12
& 0.77 $\pm$ 0.42
& 0.40 $\pm$ 0.07
& --
& 18.86 \\
TransMorph
& 68.11 $\pm$ 11.70
& 10.25 $\pm$ 3.85
& 0.06 $\pm$ 0.12
& 0.15 $\pm$ 0.05
& 46,689,459
& 0.30 \\
XMorpher
& 70.09 $\pm$ 9.53
& 8.73 $\pm$ 3.03
& 0.02 $\pm$ 0.04
& \underline{0.13 $\pm$ 0.03}
& 15,093,891
& 0.46 \\
VMambaMorph
& 74.75 $\pm$ 8.40
& 8.82 $\pm$ 3.47
& \textbf{0.00 $\pm$ 0.00}
& 0.20 $\pm$ 0.04
& 9,641,558
& 0.02 \\
Fourier-Net
& 74.79 $\pm$ 7.89
& 8.96 $\pm$ 3.57
& 0.03 $\pm$ 0.05
& 0.14 $\pm$ 0.04
& 1,113,766
& 0.02 \\
MambaMorph
& 74.84 $\pm$ 8.37
& 8.85 $\pm$ 3.47
& \textbf{0.00 $\pm$ 0.00}
& 0.20 $\pm$ 0.04
& 7,594,646
& 0.02 \\
VoxelMorph
& 74.88 $\pm$ 8.69
& 8.76 $\pm$ 3.30
& \underline{0.02 $\pm$ 0.03}
& 0.14 $\pm$ 0.03
& 327,331
& 0.02 \\
FractMorph
& 75.15 $\pm$ 8.95
& \textbf{7.84 $\pm$ 3.04}
& 0.05 $\pm$ 0.04
& 0.15 $\pm$ 0.03
& 63,910,483
& 0.36 \\
\midrule
TAMCAR-Morph-Light (T=7)
& \underline{75.45 $\pm$ 7.83}
& 8.20 $\pm$ 2.84
& 0.04 $\pm$ 0.05
& 0.17 $\pm$ 0.03
& 6,188,259
& 0.06 \\
TAMCAR-Morph (T=7)
& \textbf{76.47 $\pm$ 7.76}
& \underline{7.88 $\pm$ 2.75}
& 0.07 $\pm$ 0.05
& 0.19 $\pm$ 0.03
& 24,081,987
& 0.11 \\
\bottomrule
\end{tabular}%
}
\end{table*}

\subsection{Bidirectional Temporal Mamba Fusion Module}

The Bidirectional Temporal Mamba Fusion (BTMF) module is illustrated in Fig.~\ref{fig:temporal_mamba_module}. To model temporal dependencies associated with the temporal sequences centered on the ED and ES volumes, the module processes the deepest spatial feature representations extracted from both temporal windows. For the three shallower encoder levels, only the features corresponding to the central ED and ES volumes are retained, while the BTMF module generates temporally contextualized feature representations for the central ED and ES volumes at the deepest encoder level for the subsequent registration process.
 Let $\mathbf{F}_r^n$ denote the spatial feature representation extracted at the \(n\)-th encoder level from the whole temporal window of the ED or ES stream:

\begin{equation}
\mathbf{F}_r^n
\in
\mathbb{R}^{B\times T\times C'\times D'\times H'\times W'},
\qquad
r\in\{\mathrm{ED},\mathrm{ES}\}
\end{equation}

The feature representation at temporal index $t$ is denoted by $\mathbf{F}_{r,t}^n$, representing the corresponding volume of $\mathbf{F}_r^n$, where $t=-k,\ldots,k$, and the temporal window contains $T=2k+1$ volumes. Here, $k$ denotes the number of neighboring volumes on each side of the central volume ($t=0$) and the index $n\in\{1,2,3,4\}$ denotes the encoder level. The symbols $B$, $C'$, $D'$, $H'$, and $W'$ denote the batch size, channel and spatial dimensions of the bottleneck feature representation, respectively, with the primed dimensions varying according to the encoder stage. The BTMF module operates specifically on the deepest representations at the bottleneck, corresponding to the fourth encoder stage (\(n=4\)). In the Main and Light variants, the BTMF module operates on feature representations with 384 and 192 channels, respectively, which also correspond to the Mamba embedding dimensions. Both variants retain the same BTMF architecture, including two consecutive bidirectional Mamba layers, while the Light variant uses half the number of feature channels throughout the module.
 Before temporal modeling, the feature map associated with each volume is independently processed by a 3D convolution with a kernel size of 1, followed by instance normalization and a Leaky ReLU activation function. This feature adaptation stage recalibrates the channel-wise representation while preserving the spatial resolution:
\begin{equation}
\widehat{\mathbf{F}}_{r,t}^{n}
=
\operatorname{LeakyReLU}
\left(
\operatorname{IN}
\left(
\operatorname{Conv}_{1\times1\times1}
\left(
\mathbf{F}_{r,t}^{n}
\right)
\right)
\right),
\quad
t=-k,\ldots,k
\end{equation}
\noindent where $\widehat{\mathbf{F}}_{r,t}^{n}$ denotes the adapted feature representation obtained after applying a 3D convolution with a kernel size of 1, instance normalization, and Leaky ReLU activation to $\mathbf{F}_{r,t}^{n}$.
The adapted features are subsequently arranged according to a Temporal-First ordering, as illustrated in Fig.~\ref{fig:serialization}. Specifically, feature tokens associated with the same spatial location across consecutive time points are placed adjacently in the resulting sequence. Let
\begin{equation}
P = D'H'W'
\end{equation}
denote the total number of spatial locations at the fourth encoder level. The temporally ordered sequence is constructed as:
\begin{equation}
\mathbf{X}_{r}
=
\left[
\widehat{\mathbf f}_{1,-k},
\ldots,
\widehat{\mathbf f}_{1,k},
\widehat{\mathbf f}_{2,-k},
\ldots,
\widehat{\mathbf f}_{2,k},
\ldots,
\widehat{\mathbf f}_{P,-k},
\ldots,
\widehat{\mathbf f}_{P,k}
\right]
\end{equation}

\noindent where $\mathbf{X}_r$ denotes the temporally ordered feature sequence constructed from the adapted features of stream $r$. Each feature vector is defined as:
\begin{equation}
\widehat{\mathbf f}_{p,t}
\in
\mathbb{R}^{C'}
\end{equation}
\noindent where $p\in\{1,\ldots,P\}$ denotes the spatial-location index, and $\widehat{\mathbf f}_{p,t}$ represents the feature vector containing $C'$ channels at spatial location $p$ and temporal index $t$, extracted from $\widehat{\mathbf{F}}_{r,t}^{4}$. Accordingly, the resulting sequence has the following dimensions:

\begin{equation}
\mathbf X_r
\in
\mathbb R^{B\times PT\times C'}
\end{equation}

\noindent This Temporal-First arrangement places temporally corresponding features in close sequence proximity, facilitating the modeling of temporal variations at spatially corresponding locations.
The resulting sequence is first normalized and then processed by two consecutive bidirectional Mamba layers. By operating on the temporal-first sequence in both forward and reverse directions, these layers model temporal dependencies from complementary temporal contexts. The processing is formulated as:
\begin{equation}
\begin{aligned}
\mathbf{Z}_{r}^{(0)}
&=
\operatorname{LN}
\left(
\mathbf{X}_{r}
\right),\\
\mathbf{Z}_{r}^{(l)}
&=
\operatorname{BiMamba}^{(l)}
\left(
\mathbf{Z}_{r}^{(l-1)}
\right),
\quad l=1,2
\end{aligned}
\end{equation}
\noindent where $\operatorname{LN}$ denotes layer normalization, $\mathbf{Z}_r^{(0)}$ denotes the normalized input sequence, and $\operatorname{BiMamba}^{(l)}$ denotes the $l$-th bidirectional Mamba layer. The symbol $\mathbf{Z}_r^{(l)}$ denotes the output of the $l$-th layer, where $l\in\{1,2\}$ is the layer index.
 The output of the second bidirectional Mamba layer is subsequently transformed through a learnable linear projection:
\begin{equation}
\mathbf{Y}_{r}
=
\mathbf{Z}_{r}^{(2)}
\mathbf{W}_{\mathrm{proj}}
+
\mathbf{b}_{\mathrm{proj}}
\end{equation}

\noindent The projection parameters have the following dimensions:

\begin{equation}
\mathbf{W}_{\mathrm{proj}}
\in
\mathbb{R}^{C'\times C'},
\qquad
\mathbf{b}_{\mathrm{proj}}
\in
\mathbb{R}^{C'}
\end{equation}

\noindent where $\mathbf{W}_{\mathrm{proj}}$ and $\mathbf{b}_{\mathrm{proj}}$ denote the shared learnable weight matrix and bias vector of the linear projection, respectively. The resulting projected sequence is denoted by $\mathbf{Y}_r$.
 The projected sequence is then rearranged into its original spatio-temporal structure:
\begin{equation}
\widetilde{\mathbf{F}}_{r}^{n}
=
\mathcal{R}^{-1}
\left(
\mathbf{Y}_{r}
\right)
\end{equation}
\begin{equation}
\widetilde{\mathbf{F}}_{r}^{n}
\in
\mathbb{R}^{B\times T\times C'\times D'\times H'\times W'}
\end{equation}

\noindent where \(\mathcal{R}^{-1}\) denotes the inverse rearrangement from the temporal-first sequence representation to the spatio-temporal feature representation.
  The temporally contextualized bottleneck representation of the central volume
is denoted by $\mathbf{h_r}$:

\begin{equation}
\mathbf{h}_r \equiv \widetilde{\mathbf{F}}_{r,0}^{n},
\qquad r\in\{\mathrm{ED},\mathrm{ES}\}
\end{equation}

\noindent To explicitly expose the decoder to the feature discrepancy between the
ES and ED volumes, the difference between these bottleneck representations
is computed and normalized as:
\begin{equation}
\boldsymbol{\delta}
=
\operatorname{IN}
\left(
\mathbf{h}_{\mathrm{ES}}
-
\mathbf{h}_{\mathrm{ED}}
\right)
\end{equation}

\noindent where $\boldsymbol{\delta}$ denotes the normalized feature difference between the temporally contextualized ES and ED feature representations. Instance normalization reduces sensitivity to variations in the absolute scale and mean of the feature differences, while retaining their spatially varying patterns. This allows the decoder to exploit the relative spatial structure of the discrepancies between the two feature representations rather than relying on their raw magnitudes.
 The temporally contextualized ED and ES representations are then combined
with the central-volume features retained from the three shallower encoder
levels to form the feature hierarchies:
\begin{equation}
\mathcal{F}_{r}
=
\left[
\mathbf{F}_{r,0}^{1},
\mathbf{F}_{r,0}^{2},
\mathbf{F}_{r,0}^{3},
\mathbf{h_r}
\right],
\qquad r\in\{\mathrm{ED},\mathrm{ES}\}
\end{equation}

\noindent where $\mathcal{F}_r$ denotes the multiscale feature hierarchy for stream $r$. The feature maps $\mathbf{F}_{r,0}^{1}$, $\mathbf{F}_{r,0}^{2}$, and $\mathbf{F}_{r,0}^{3}$ represent the central-volume features retained from the first, second, and third encoder levels, respectively, while $\mathbf{h_r}$ denotes the temporally contextualized bottleneck representation of the central volume, as defined above.

\begin{figure*}[!t]
    \centering
    \includegraphics[width=\textwidth]{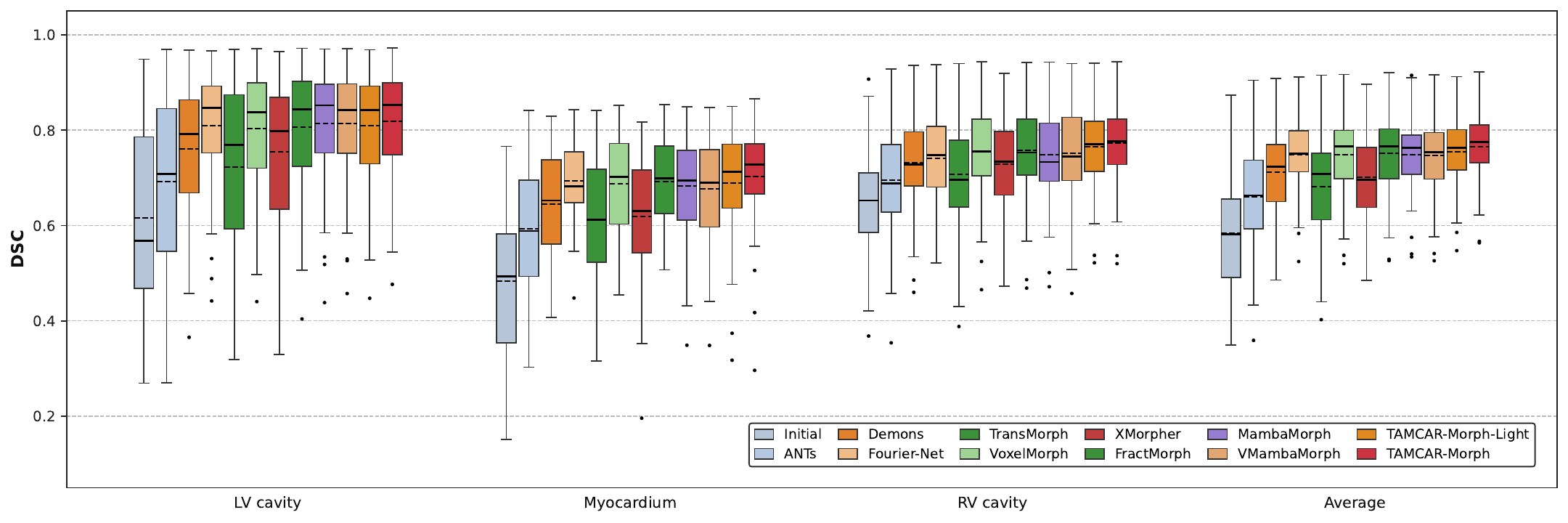}
    \captionsetup{justification=centering}
    \caption{Boxplot comparison of DSC values across the left ventricular cavity, myocardium, and right ventricular cavity, and the average DSC across the three structures, for the initial alignment and evaluated registration methods on the ACDC dataset.}
    \label{fig:dsc_boxplot}
\end{figure*}

\subsection{Hierarchical Displacement Decoder}

To estimate the dense 3D displacement field, we employ a hierarchical decoder comprising three decoding stages followed by a final prediction head. The decoding process starts from deep features at $1/16$ of the input resolution along each spatial dimension. The temporally contextualized features of the central ED and ES volumes, together with the normalized feature difference, which share the same spatial resolution, are concatenated along the channel dimension to form the initial decoder representation:
\begin{equation}
\mathbf{x}_{3}
=
\mathbf{h}_{\mathrm{ED}}
\Vert
\mathbf{h}_{\mathrm{ES}}
\Vert
\boldsymbol{\delta}
\end{equation}

\noindent where $\mathbf{h}_{\mathrm{ED}}$ and $\mathbf{h}_{\mathrm{ES}}$ denote the temporally contextualized deepest feature representations of the central ED and ES volumes, respectively; $\boldsymbol{\delta}$ denotes their normalized feature difference; $\mathbf{x}_{3}$ denotes the initial decoder representation; and $\Vert$ denotes concatenation along the channel dimension.
  The three decoding stages share the same architectural configuration. At each stage, the feature propagated through the main decoding path is first upsampled using a 3D transposed convolution with a stride of 2, which doubles the resolution along each spatial dimension while reducing the number of feature channels. In the skip pathway of the same stage, the corresponding multi-scale encoder features of the central ED and ES volumes are concatenated along the channel dimension. The resulting representation is passed through a skip adapter comprising a 3D convolution with a kernel size of 1 to halve the number of channels to match that of the upsampled feature at the same stage. The adapted skip feature at each scale is defined as:

\begin{equation}
\mathbf{s}_{i-1}
=
\mathcal{A}_{i-1}
\left(
\mathbf{F}_{\mathrm{ED},0}^{i}
\Vert
\mathbf{F}_{\mathrm{ES},0}^{i}
\right),
\qquad
i\in\{1,2,3\}
\end{equation}

\noindent where $\mathbf{s}_{i-1}$ denotes the adapted skip feature at scale $i-1$, and $\mathcal{A}_{i-1}$ denotes the corresponding skip adapter. The index $i\in\{1,2,3\}$ identifies the encoder level supplying the skip features and the corresponding decoder stage, with the stages executed successively in descending order from $i=3$ to $i=1$.
The upsampled feature from the main decoding path is then concatenated with the corresponding adapted skip feature along the channel dimension. The combined representation is processed by two successive 3D convolutional layers with a kernel of size 3, each followed by instance normalization and Leaky ReLU activation. The three decoding stages are expressed in a unified form as:

\begin{equation}
\mathbf{x}_{i-1}
=
\mathcal{C}_{i}
\left(
\mathcal{T}_{i}(\mathbf{x}_{i})
\Vert
\mathbf{s}_{i-1}
\right)
\end{equation}

\noindent where $\mathbf{x}_{i}$ and $\mathbf{x}_{i-1}$ denote the input and output feature representations of decoding stage $i$, respectively; $\mathcal{T}_{i}$ denotes the 3D transposed convolution used for upsampling at stage $i$; and $\mathcal{C}_{i}$ denotes the two-layer convolutional sequence described above. In the Main variant, the output channel dimensions of the three upsampling stages are [192, 96, 48], while the input channel dimensions of the corresponding skip adapters are [384, 192, 96]. In the Light variant, all these channel dimensions are halved. Both variants retain the same skip-connection design, three-stage decoder structure, and final three-channel output for displacement field prediction.
 After the three decoding stages, the resulting feature representation remains at half the spatial resolution of the input 3D volumes. The final prediction head restores the full spatial resolution through trilinear interpolation with a scale factor of two. The upsampled representation is processed by a 3D convolution, followed by a final 3D convolution with three output channels. The decoder output is given by:

\begin{equation}
\phi
=
\mathcal{H}
\left(
\mathbf{x}_{0}
\right)
\end{equation}

\noindent where $\mathcal{H}$ denotes the final prediction head, $\mathbf{x}_{0}$ is the output of the third decoding stage, and $\phi$ represents the predicted dense 3D displacement field. The decoder therefore produces a three-component displacement vector for each voxel, corresponding to the three spatial dimensions.

\begin{figure*}[t]
    \centering
    \includegraphics[width=\textwidth]{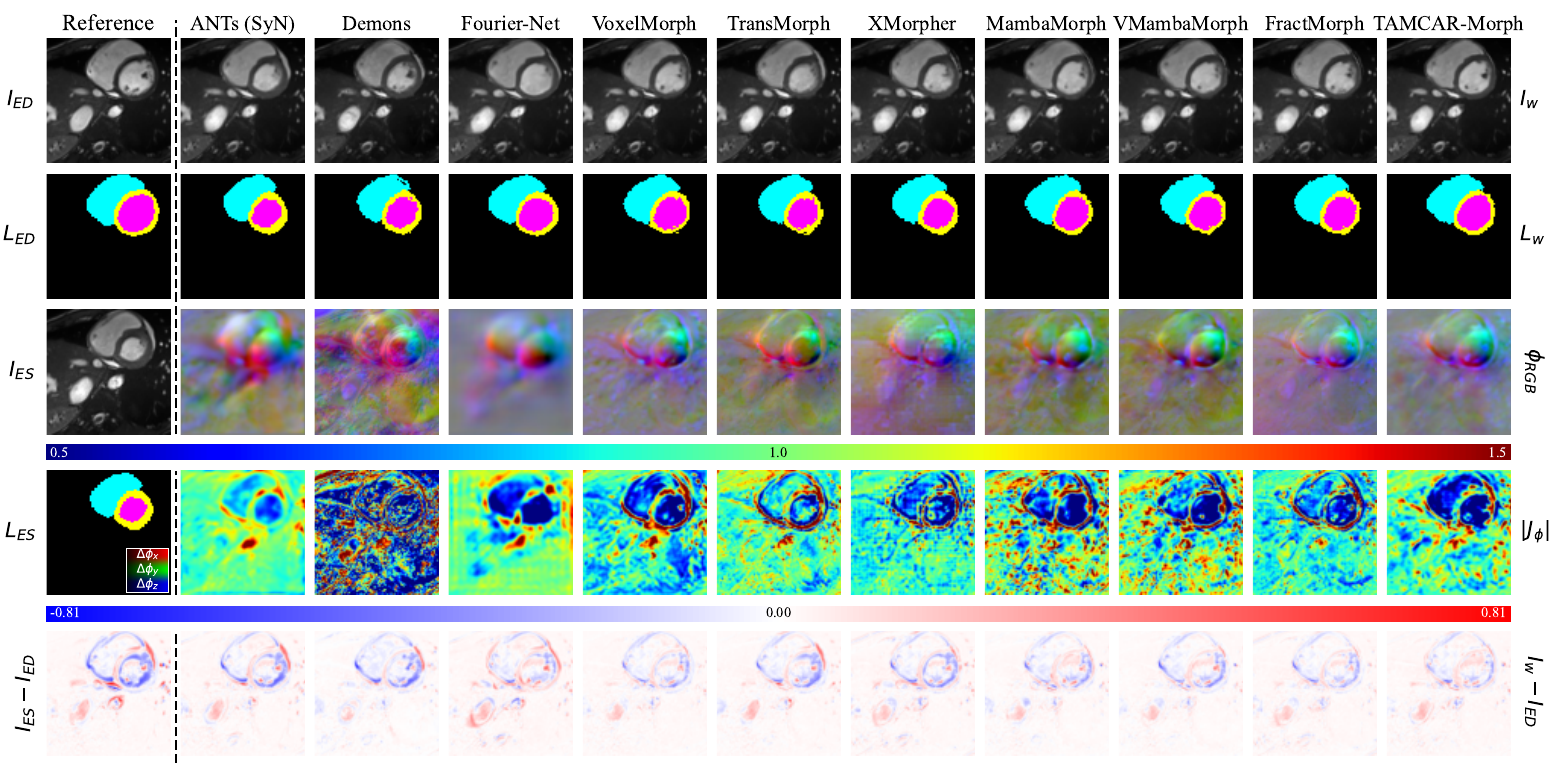}
    \captionsetup{justification=raggedright, singlelinecheck=false}
    \caption{Qualitative comparison of cardiac registration methods on the ACDC dataset. The leftmost column shows the reference inputs, including the fixed end-diastolic (ED) image and label ($I_{ED}, L_{ED}$), the moving end-systolic (ES) image and label ($I_{ES}, L_{ES}$), and their initial intensity difference before registration ($I_{ES}-I_{ED}$). For each evaluated method, the subsequent columns show, from top to bottom, the warped image ($I_w$) and label ($L_w$), the RGB visualization of the predicted deformation field ($\phi_{RGB}$), the Jacobian determinant map ($|J_{\phi}|$), and the final intensity error map ($I_w-I_{ED}$), expressed in dimensionless normalized intensity units. The visualization indicates that TAMCAR-Morph provides improved anatomical alignment compared with the baseline methods.}
    \label{fig:qualitative_comparison}
\end{figure*}

\subsection{Differentiable Spatial Transformation}

To generate the warped image using the predicted 3D displacement field, we employ the spatial transformation introduced by \citet{jaderberg2015spatial}. Since this transformation is differentiable, the gradients of the similarity loss can be backpropagated through the warping step to optimize the network parameters.
 Let \(p\) denote a voxel coordinate on the output grid. We obtain its corresponding sampling position in the ES image as:

\begin{equation}
p' = T_{\phi}(p)=p+\phi(p)
\label{eq:sampling_location}
\end{equation}

\noindent where $p'$ denotes the corresponding sampling coordinate in the ES image, $\phi(p)$ represents the predicted displacement at $p$ and $T_{\phi}$ denotes the corresponding spatial transformation. The warped intensity is then defined as:

\begin{equation}
I_w(p)
=
I_{\mathrm{ES}}
\left(
p'
\right)
\end{equation}

\noindent where $I_w(p)$ denotes the intensity of the warped ES image at the output voxel coordinate $p$, and $I_{\mathrm{ES}}$ denotes the ES image. Since the coordinates of $p'$ may be non-integer, we compute the corresponding intensity using trilinear interpolation:

\begin{equation}
I_w(p)
=
\sum_{q\in\mathcal{N}(p')}
I_{\mathrm{ES}}(q)
\prod_{d\in\{x,y,z\}}
\left(
1-
\left|
p'_d-q_d
\right|
\right)
\end{equation}

\noindent where $\mathcal{N}(p')$ contains the eight neighboring voxels of $p'$, $q$ denotes one of these neighboring voxel coordinates, and $d\in\{x,y,z\}$ indexes the three spatial dimensions. 

\begin{table*}[t]
\centering
\textbf{TABLE 2}\\
\captionsetup{justification=centering}
\caption*{Quantitative comparison with baseline registration methods on the M\&Ms dataset. Values are reported as mean $\pm$ standard deviation. The best and second-best results are highlighted in bold and underlined, respectively.}
\vspace{2mm}
\label{tab:mnm_comparison}
\resizebox{\textwidth}{!}{%
\begin{tabular}{llccccc}
\toprule
Method
& DSC (\%) $\uparrow$
& HD95 (mm) $\downarrow$
& $\%|J_{\phi}| \leq 0$ $\downarrow$
& $\mathrm{STD}(|J_{\phi}|)$ $\downarrow$
& Parameters
& Time (s) \\
\midrule
Initial
& 52.54 $\pm$ 10.23
& 13.58 $\pm$ 3.79
& --
& --
& --
& -- \\
\midrule
Demons
& 56.08 $\pm$ 9.97
& 13.10 $\pm$ 3.69
& 0.30 $\pm$ 0.13
& 0.39 $\pm$ 0.05
& --
& 19.37 \\
ANTs (SyN)
& 72.00 $\pm$ 9.12
& 12.23 $\pm$ 4.27
& \textbf{0.00 $\pm$ 0.00}
& \underline{0.14 $\pm$ 0.03}
& --
& 25.80 \\
XMorpher
& 65.93 $\pm$ 7.38
& 11.01 $\pm$ 2.68
& 0.10 $\pm$ 0.07
& 0.21 $\pm$ 0.02
& 15,093,891
& 0.43 \\
TransMorph
& 67.17 $\pm$ 7.65
& 11.31 $\pm$ 3.21
& 0.44 $\pm$ 0.18
& 0.27 $\pm$ 0.03
& 46,689,459
& 0.09 \\
VoxelMorph
& 67.23 $\pm$ 7.59
& 11.80 $\pm$ 3.47
& 0.16 $\pm$ 0.15
& 0.19 $\pm$ 0.03
& 327,331
& 0.05 \\
Fourier-Net
& 69.89 $\pm$ 6.79
& 12.07 $\pm$ 4.03
& \underline{0.03 $\pm$ 0.10}
& \textbf{0.12 $\pm$ 0.03}
& 1,113,766
& 0.01 \\
MambaMorph
& 70.68 $\pm$ 7.02
& 10.78 $\pm$ 2.97
& \textbf{0.00 $\pm$ 0.00}
& 0.22 $\pm$ 0.02
& 7,594,646
& 0.09 \\
VMambaMorph
& 71.17 $\pm$ 6.96
& 10.78 $\pm$ 2.93
& \textbf{0.00 $\pm$ 0.00}
& 0.23 $\pm$ 0.02
& 9,641,558
& 0.08 \\
FractMorph
& 72.02 $\pm$ 6.88
& 10.52 $\pm$ 2.99
& 0.07 $\pm$ 0.08
& 0.20 $\pm$ 0.03
& 63,910,483
& 1.98 \\
\midrule
TAMCAR-Morph-Light (T=7)
& \underline{72.41 $\pm$ 6.17}
& \underline{10.28 $\pm$ 2.70}
& 0.03 $\pm$ 0.03
& 0.19 $\pm$ 0.02
& 6,188,259
& 0.38 \\
TAMCAR-Morph (T=7)
& \textbf{72.47 $\pm$ 6.50}
& \textbf{10.16 $\pm$ 2.71}
& 0.11 $\pm$ 0.08
& 0.24 $\pm$ 0.02
& 24,081,987
& 0.75 \\
\bottomrule
\end{tabular}%
}
\end{table*}

\begin{table}[t]
\centering
\textbf{TABLE 3}\\
\captionsetup{justification=centering}
\caption*{Statistical significance ($p$-values) of TAMCAR-Morph compared with baseline methods in terms of DSC and HD95 on the ACDC and M\&Ms datasets using the two-sided Wilcoxon signed-rank test.}
\label{tab:statistical_significance}
\vspace{2mm}
\footnotesize
\setlength{\tabcolsep}{3pt}
\renewcommand{\arraystretch}{1.1}

\setlength{\tabcolsep}{2pt}
\begin{tabular*}{\columnwidth}{@{\extracolsep{\fill}}lcccc@{}}
\toprule
Datasets & \multicolumn{2}{c}{ACDC} & \multicolumn{2}{c}{M\&Ms} \\
\cmidrule(lr){2-3} \cmidrule(l){4-5}
 & \begin{tabular}[t]{@{}c@{}}p-value\\(DSC)\end{tabular}
 & \begin{tabular}[t]{@{}c@{}}p-value\\(HD95)\end{tabular}
 & \begin{tabular}[t]{@{}c@{}}p-value\\(DSC)\end{tabular}
 & \begin{tabular}[t]{@{}c@{}}p-value\\(HD95)\end{tabular} \\
\midrule
Initial       & $<0.0001$ & $<0.0001$ & $<0.0001$ & $<0.0001$ \\
ANTs (SyN)    & $<0.0001$ & $<0.0001$ & $0.9353$  & $<0.0001$ \\
Demons        & $<0.0001$ & $<0.0001$ & $<0.0001$ & $<0.0001$ \\
TransMorph    & $<0.0001$ & $<0.0001$ & $<0.0001$ & $<0.0001$ \\
XMorpher      & $<0.0001$ & $<0.0001$ & $<0.0001$ & $<0.0001$ \\
VMambaMorph   & $<0.0001$ & $<0.0001$ & $<0.0001$ & $<0.0001$ \\
Fourier-Net   & $<0.001$  & $<0.0001$ & $<0.0001$ & $<0.0001$ \\
MambaMorph    & $<0.0001$ & $<0.0001$ & $<0.0001$ & $<0.0001$ \\
VoxelMorph    & $<0.001$  & $<0.0001$ & $<0.0001$ & $<0.0001$ \\
FractMorph    & $<0.01$   & $0.8484$  & $0.0559$  & $<0.001$  \\
\bottomrule
\end{tabular*}
\end{table}

\subsection{Loss Function}
Following the unsupervised loss function introduced in VoxelMorph~\citep{balakrishnan2019voxelmorph}, the proposed network is optimized using an objective function composed of two complementary terms: a similarity loss, which evaluates the alignment between the ED and warped ES images, and a smoothness loss, which regularizes the predicted displacement field.
The overall objective function is defined as:

\begin{equation}
\mathcal{L}_{\mathrm{total}}
=
\mathcal{L}_{\mathrm{sim}}
+
\lambda \mathcal{L}_{\mathrm{smooth}}
\end{equation}

\noindent where $\mathcal{L}_{\mathrm{sim}}$ and $\mathcal{L}_{\mathrm{smooth}}$ denote the similarity and smoothness terms, respectively, and $\lambda$ controls the contribution of the smoothness regularization. Let $I_{\mathrm{ED}}$ denote the ED image. The warped ES image can be expressed as:

\begin{equation}
I_w
=
I_{\mathrm{ES}}
\circ
T_{\phi}
\end{equation}

\noindent where $I_w$ denotes the warped ES image obtained by applying the spatial transformation $T_{\phi}$ induced by the predicted displacement field $\phi$ to $I_{\mathrm{ES}}$.

\subsubsection{Similarity Loss}

The similarity term is formulated using Local Normalized Cross-Correlation (LNCC). Instead of directly comparing the intensity values of corresponding voxels, which may be affected by intensity differences between the two images, LNCC measures the local correlation of intensity variations within a neighborhood surrounding each voxel. For each voxel $p$, the local normalized cross-correlation is computed as:

\begin{equation}
CC(p)=
\frac{
\left[
\displaystyle
\sum_{p_i\in\mathcal{N}(p)}
\left(
I_{\mathrm{ED}}(p_i)-\mu_{\mathrm{ED}}(p)
\right)
\left(
I_w(p_i)-\mu_w(p)
\right)
\right]^2
}{
\begin{aligned}
&
\left[
\displaystyle
\sum_{p_i\in\mathcal{N}(p)}
\left(
I_{\mathrm{ED}}(p_i)-\mu_{\mathrm{ED}}(p)
\right)^2
\right]
\\
&\times
\left[
\displaystyle
\sum_{p_i\in\mathcal{N}(p)}
\left(
I_w(p_i)-\mu_w(p)
\right)^2
\right]
+\varepsilon
\end{aligned}
}
\end{equation}

\noindent where $\mathcal{N}(p)$ denotes the local neighborhood centered at voxel $p$, $p_i$ denotes the coordinate of the $i$-th voxel within the local neighborhood $\mathcal{N}(p)$, $\mu_{\mathrm{ED}}(p)$ and $\mu_w(p)$ represent the mean intensities of the ED and warped ES images within that neighborhood, respectively, and $\varepsilon$ is a small constant introduced to avoid numerical instability. The similarity loss is then defined as:

\begin{equation}
\mathcal{L}_{\mathrm{sim}}
=
1-
\frac{1}{|\Omega|}
\sum_{p\in\Omega}
CC(p)
\end{equation}

\noindent where $\Omega$ denotes the image domain and $|\Omega|$ is the total number of voxels.

\subsubsection{Smoothness Loss}

Although the similarity term guides the alignment of the two images, it does not explicitly constrain the spatial behavior of the predicted displacement field. Therefore, a smoothness regularization term is incorporated to suppress abrupt local variations in the estimated displacement field. The smoothness loss is defined as:

\begin{equation}
\mathcal{L}_{\mathrm{smooth}}
=
\sum_{p\in\Omega}
\left\|
\nabla\phi(p)
\right\|_2^2
\end{equation}

\noindent where $\Omega$ denotes the image domain, $p$ is a voxel location, and $\nabla\phi(p)$ represents the spatial gradient of the displacement field at voxel $p$. The partial derivatives are approximated using first-order forward differences between adjacent voxels. Specifically,

\begin{equation}
\frac{\partial\phi(x,y,z)}{\partial x}
\approx
\phi(x+1,y,z)-\phi(x,y,z)
\end{equation}

\noindent And similarly for the remaining spatial directions.

\begin{figure*}[!t]
    \centering
    \includegraphics[width=\textwidth]{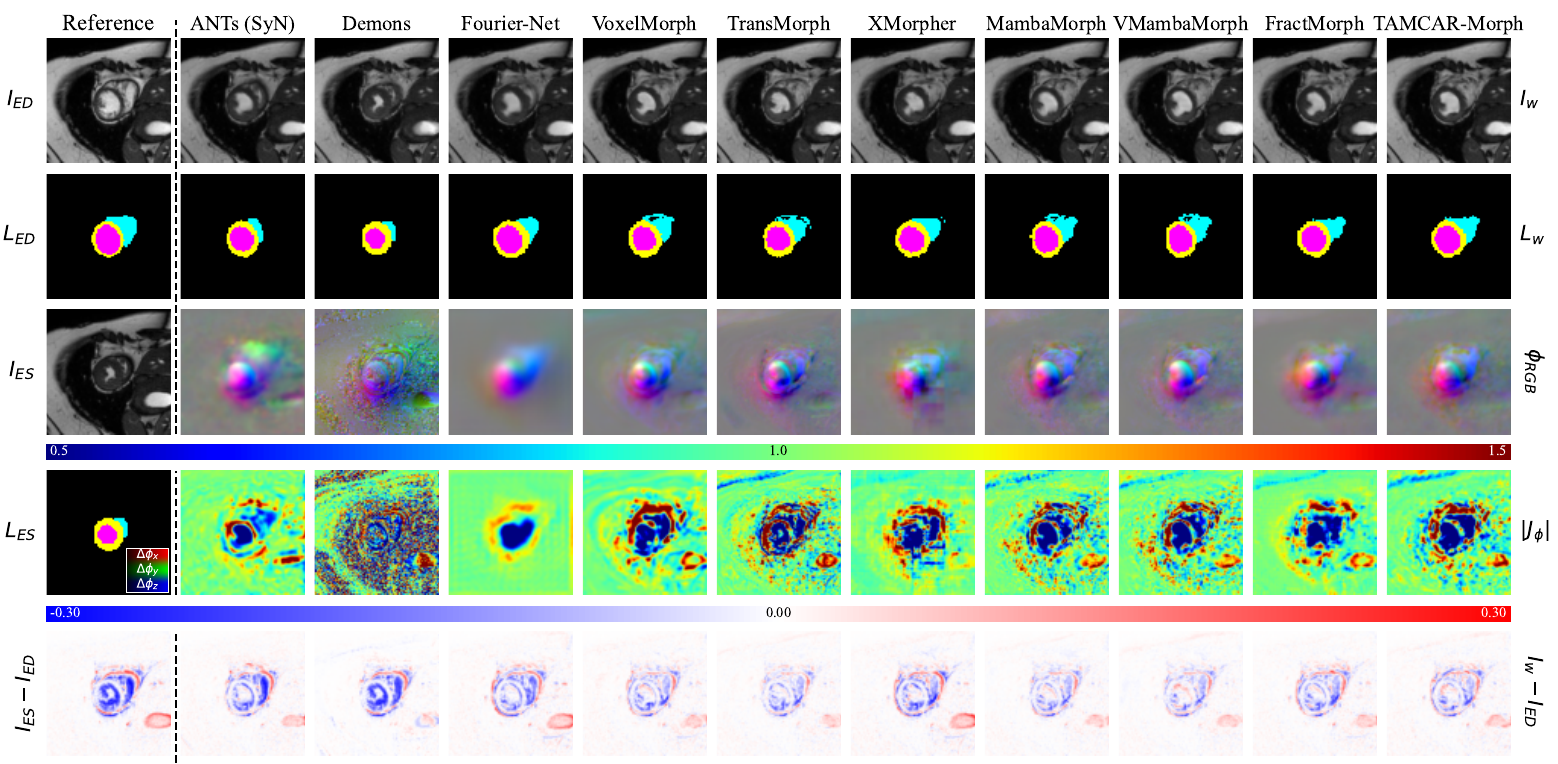}
    \captionsetup{justification=raggedright, singlelinecheck=false}
    \caption{Qualitative comparison of cardiac MRI registration methods on the M\&Ms dataset. The reference inputs, warped images and labels, deformation-field visualizations, Jacobian determinant maps, and residual intensity-error maps follow the same arrangement and notation as in Fig.~6.}
    \label{fig:qualitative_comparison_mnm}
\end{figure*}

\section{Experiments and Results}
\subsection{Dataset}
\label{sec:dataset}

We conducted all experiments using two publicly available cardiac cine MRI datasets: ACDC~\citep{bernard2018deep} and M\&Ms~\citep{Campello2021}. Both datasets provide expert manual annotations of the left ventricle (LV), right ventricle (RV), and myocardium (Myo) at the end-diastolic (ED) and end-systolic (ES) phases. The ACDC dataset contains 150 subjects equally distributed across five clinical groups: normal subjects (NOR), myocardial infarction (MINF), dilated cardiomyopathy (DCM), hypertrophic cardiomyopathy (HCM), and abnormal right ventricle (RV), with 30 subjects in each group. Following the official test split, 10 subjects from each group were reserved for testing. We randomly divided the remaining 20 subjects in each group into training and validation sets using a fixed random seed, allocating 18 subjects for training and 2 for validation. This resulted in 90 training subjects, 10 validation subjects, and 50 test subjects. For M\&Ms, we used 320 annotated cases, comprising 150 training, 34 validation, and 136 test cases. The M\&Ms dataset includes healthy subjects and patients with various cardiovascular conditions, including hypertrophic cardiomyopathy (HCM), dilated cardiomyopathy (DCM), hypertensive heart disease (HHD), abnormal right ventricle (ARV), athlete's heart syndrome (AHS), ischemic heart disease (IHD), and left ventricular non-compaction (LVNC). For both datasets, two temporal windows of length $T$ were extracted from each cine sequence, centered on the ED and ES phases, respectively, to incorporate temporal information from neighboring cardiac volumes. Circular indexing was applied during temporal window extraction to handle sequence boundaries by wrapping indices around the sequence. The extracted temporal windows centered on the ED and ES phases were used as the two input sequences to the proposed registration network. Each selected 3D volume was independently normalized to the range $[0,1]$ using min--max normalization and subsequently adjusted to a fixed spatial size of $16 \times 128 \times 128$ voxels using center cropping with zero padding where necessary.

\subsection{Evaluation Metrics}

\subsubsection{Dice Similarity Coefficient}

We use the Dice Similarity Coefficient (DSC) to evaluate the overlap between the regions of the ED image and the warped ES image. The DSC is defined as:

\begin{equation}
\text{DSC}(X, Y) = \frac{2|X \cap Y|}{|X| + |Y|}
\end{equation}
where $X$ and $Y$ denote the two compared regions, and $|\cdot|$ denotes cardinality. The DSC ranges from 0 to 1, with higher values indicating greater registration accuracy.

\subsubsection{95th Percentile Hausdorff Distance (HD95)}
We assess the anatomical boundary alignment using the HD95. This metric measures the Euclidean distance from each point on the boundary of either segmentation mask to its nearest point on the boundary of the corresponding mask. HD95 is defined as

\begin{equation}
\begin{aligned}
\mathrm{HD}_{95}(A,B) ={} & P_{95}\biggl(
\left\{\min_{b\in B} d(a,b) \mid a\in A\right\} \\
&\quad \cup \left\{\min_{a\in A} d(b,a) \mid b\in B\right\}
\biggr)
\end{aligned}
\end{equation}

\noindent where $A$ and $B$ denote the boundaries of the ED and warped ES segmentation masks, respectively, $d(\cdot,\cdot)$ represents the Euclidean distance between two boundary points, and $P_{95}$ denotes the 95th percentile of the resulting set of distances. Lower HD95 values indicate more accurate anatomical boundary alignment.

\subsubsection{Percentage of Non-positive Jacobian}

We evaluate the local orientation preservation of the deformation field using the percentage of non-positive Jacobian determinants. Here, $\mathbf{J}_{\phi}(p)=\mathbf{I}+\nabla\phi(p)$ denotes the Jacobian matrix at voxel $p$, where $\mathbf{I}$ is the identity matrix and $\nabla\phi(p)$ represents the spatial gradient of the displacement field. Voxels satisfying $|\mathbf{J}_{\phi}(p)|\leq0$ are considered to have non-positive Jacobian determinants. The Jacobian determinant represents the local volume scaling introduced by the deformation field, and negative values indicate local orientation reversal (folding), whereas zero values correspond to locally singular transformations. The percentage of non-positive Jacobian determinants is computed as the ratio of the number of voxels with non-positive Jacobian determinants to the total number of voxels in the 3D volume. Lower values therefore indicate fewer local folding and singularity artifacts, suggesting better preservation of local orientation in the deformation field.

\begin{table*}[t]
\centering
\textbf{TABLE 4}\\
\captionsetup{justification=centering}
\caption*{Summary of the baseline registration methods, implementations, and key settings.}
\label{tab:baseline_methods}
\vspace{2mm}
\small
\setlength{\tabcolsep}{6pt}
\renewcommand{\arraystretch}{1.1}
\begin{tabular}{llll}
\toprule
Method & Type & Implementation & Key settings \\
\midrule
ANTs (SyN)~\citep{avants2008symmetric} & Traditional & ANTsPy\footnotemark[1] & iterations (100, 80, 60); defaults otherwise \\
Demons~\citep{thirion1998image} & Traditional & SimpleITK\footnotemark[2] & 200 iterations; Gaussian $\sigma = 5.0$ \\
VoxelMorph~\citep{balakrishnan2019voxelmorph} & CNN & VoxelMorph\footnotemark[3] & learning rate $= 1 \times 10^{-4}$ \\
Fourier-Net~\citep{jia2023fouriernet} & CNN & Fourier-Net\footnotemark[4] & learning rate $= 1 \times 10^{-4}$ \\
TransMorph~\citep{chen2022transmorph} & Transformer & TransMorph\footnotemark[5] & learning rate $= 1 \times 10^{-4}$ \\
XMorpher~\citep{shi2022xmorpher} & Transformer & XMorpher\footnotemark[6] & learning rate $= 1 \times 10^{-4}$ \\
FractMorph~\citep{kebriti2025fractmorph} & Transformer & FractMorph\footnotemark[7] & learning rate $= 1 \times 10^{-4}$ \\
MambaMorph~\citep{guo2024mambamorph} & Mamba & MambaMorph\footnotemark[8] & learning rate $= 1 \times 10^{-4}$ \\
VMambaMorph~\citep{wang2024vmambamorph} & Mamba & VMambaMorph\footnotemark[9] & learning rate $= 1 \times 10^{-4}$ \\
\bottomrule
\end{tabular}
\end{table*}

\subsubsection{Standard Deviation of Jacobian Determinant Values}

We assess the spatial uniformity of local volume scaling in the deformation field using the standard deviation of the absolute Jacobian determinant values. This metric characterizes the spatial variability of local volume scaling throughout the deformation field. The standard deviation is defined as:

\begin{equation}
\sigma_{|J|}
=
\sqrt{
\frac{1}{N-1}
\sum_{p\in\Omega}
\left(
|J_{\phi}(p)|-\mu_{|J|}
\right)^2
}
\end{equation}

\noindent where $|J_{\phi}(p)|$ denotes the absolute value of the Jacobian determinant at voxel $p$, $\mu_{|J|}$ is the mean absolute Jacobian determinant over the image domain $\Omega$, and $N$ is the total number of voxels. Lower values indicate less spatial variability in the magnitude of local volume scaling across the image domain.

\subsubsection{Model Size} 
We assess the architectural complexity of the model using the total number of trainable parameters. A lower parameter count indicates a more compact model with reduced memory requirements.

\subsubsection{Inference Time}
This metric represents the average time required by a model to estimate the deformation field for a single registration case.

\subsection{Implementation Details}

Experiments on the ACDC dataset were conducted using an NVIDIA RTX 3080 Ti GPU (12 GB VRAM), whereas the M\&Ms experiments were performed using an NVIDIA T4 GPU (16 GB VRAM). All learning-based models were trained for 400 epochs on ACDC and 200 epochs on M\&Ms, using the Adam optimizer with a batch size of 1. The learning rate for the proposed TAMCAR-Morph and TAMCAR-Morph-Light variants was set to $1\times10^{-4}$. The loss function was defined as described in Section~3.7, with a local similarity window size of 9 and the smoothness regularization weight set to $\lambda=1$. For comparisons with other methods, a temporal context length of $T=7$ was used for both proposed variants, TAMCAR-Morph and TAMCAR-Morph-Light. As described in Section~\ref{sec:dataset}, for both datasets, all learning-based methods were trained and validated using the same training and validation splits, and all approaches, including non-learning-based methods, were evaluated on the same test split. The implementation details and key settings of the baseline registration methods are summarized in Table~4.

\begin{table*}[t]
\centering
\textbf{TABLE 5}\\
\captionsetup{justification=centering}
\caption*{Ablation study on the temporal context length $T$ for the Main and Light variant on the ACDC dataset. Values are reported as mean $\pm$ standard deviation.}
\label{tab:ablation_t}
\vspace{2mm}

\small
\setlength{\tabcolsep}{3pt}
\renewcommand{\arraystretch}{1.05}

\begin{tabular}{ccccccc}
\toprule
Variant
& $T$
& DSC (\%) $\uparrow$
& HD95 (mm) $\downarrow$
& $\%|J_{\phi}| \leq 0$ $\downarrow$
& $\mathrm{STD}(|J_{\phi}|)$ $\downarrow$
& Time (s) \\
\midrule

Light
& 1
& 74.93 $\pm$ 8.17
& 8.24 $\pm$ 2.79
& 0.07 $\pm$ 0.06
& 0.19 $\pm$ 0.03
& 0.03 \\

Light
& 3
& 75.06 $\pm$ 8.08
& \underline{8.19 $\pm$ 2.76}
& \underline{0.06 $\pm$ 0.05}
& \underline{0.19 $\pm$ 0.03}
& 0.04 \\

Light
& 5
& \underline{75.35 $\pm$ 8.00}
& \textbf{8.01 $\pm$ 2.58}
& 0.07 $\pm$ 0.05
& 0.20 $\pm$ 0.03
& 0.04 \\

Light
& 7
& \textbf{75.45 $\pm$ 7.83}
& 8.20 $\pm$ 2.84
& \textbf{0.04 $\pm$ 0.05}
& \textbf{0.17 $\pm$ 0.03}
& 0.06 \\

\midrule

Main
& 1
& 75.65 $\pm$ 8.32
& 8.10 $\pm$ 2.96
& 0.11 $\pm$ 0.07
& 0.20 $\pm$ 0.03
& 0.04 \\

Main
& 3
& 75.91 $\pm$ 8.33
& \underline{8.04 $\pm$ 2.89}
& 0.09 $\pm$ 0.06
& 0.20 $\pm$ 0.03
& 0.05 \\

Main
& 5
& \underline{76.03 $\pm$ 8.16}
& 8.05 $\pm$ 2.90
& \underline{0.08 $\pm$ 0.06}
& \underline{0.20 $\pm$ 0.04}
& 0.08 \\

Main
& 7
& \textbf{76.47 $\pm$ 7.76}
& \textbf{7.88 $\pm$ 2.75}
& \textbf{0.07 $\pm$ 0.05}
& \textbf{0.19 $\pm$ 0.03}
& 0.11 \\

\bottomrule
\end{tabular}

\vspace{1mm}
\begin{minipage}{0.95\textwidth}
\end{minipage}

\end{table*}

\subsection{Comparison to Baseline Methods}

\subsubsection{Registration Accuracy}

As shown in Table~1, TAMCAR-Morph (T=7) achieves the highest DSC among all evaluated methods (76.47 ± 7.76\%), followed by its Light variant, TAMCAR-Morph-Light (75.45 ± 7.83\%). Compared with FractMorph, which achieved the highest DSC among previously reported methods, the proposed Main and Light variants yield improvements of 1.32 and 0.30 percentage points, respectively. In terms of HD95, TAMCAR-Morph achieves 7.88 ± 2.75 mm, closely approaching the best result obtained by FractMorph (7.84 ± 3.04 mm). Both proposed variants also achieve higher DSC values than the Mamba-based registration methods, MambaMorph and VMambaMorph. The distribution of DSC values across the evaluated cardiac structures is further illustrated in Fig.~5, showing the performance variability of the proposed method and the compared registration approaches. Regarding deformation-field regularity, TAMCAR-Morph and its Light variant achieve non-positive Jacobian percentages of 0.07 ± 0.05\% and 0.04 ± 0.05\%, respectively. TAMCAR-Morph yields a lower mean value than ANTs (0.93 ± 3.01\%) and Demons (0.77 ± 0.42\%), while the Light variant achieves lower mean values than several baseline methods, including TransMorph and FractMorph. In terms of Jacobian standard deviation, the two variants obtain values of 0.19 ± 0.03 and 0.17 ± 0.03, respectively, both lower than those reported by VMambaMorph and MambaMorph (0.20 ± 0.04 for both).
For the M\&Ms dataset, TAMCAR-Morph achieves the highest DSC (72.47 ± 6.50\%) and the lowest HD95 (10.16 ± 2.71 mm) among the evaluated methods, as reported in Table~2. Compared with FractMorph, the strongest baseline in this comparison, the proposed method improves the DSC by 0.45 percentage points and reduces HD95 by 0.36 mm. TAMCAR-Morph-Light also ranks second in both metrics, achieving a DSC of 72.41 ± 6.17\% and an HD95 of 10.28 ± 2.70 mm. The relatively small performance gap between the two variants suggests that the Light variant retains registration accuracy close to that of the Main variant. Qualitative comparisons of the registration results are presented in Figs.~6 and~7, showing the warped images and labels, deformation fields, Jacobian determinant maps, and residual intensity errors for the evaluated methods.
Statistical significance between TAMCAR-Morph and each competing method was evaluated using a two-sided Wilcoxon signed-rank test on DSC and HD95 across both datasets, as reported in Table~3. On ACDC, all pairwise DSC comparisons were statistically significant (p < 0.01). For HD95, the differences were significant for all methods except FractMorph. Although FractMorph achieved a slightly lower HD95 than TAMCAR-Morph (7.84 vs. 7.88 mm), this difference was not statistically significant (p = 0.8484). On M\&Ms, the DSC differences with ANTs and FractMorph did not reach statistical significance (p = 0.9353 and p = 0.0559, respectively), whereas the comparisons with the other methods were significant (p < 0.0001). In contrast, TAMCAR-Morph achieved significantly lower HD95 than all evaluated methods, including FractMorph (p < 0.001 for FractMorph and p < 0.0001 for the remaining methods).

\subsubsection{Computational Efficiency}

As reported in Table 1, the Main variant of our proposed model contains 24.08 million parameters, which is more than the evaluated methods based on Mamba and CNN architectures but fewer than those of Transformer-based methods such as TransMorph and FractMorph. However, XMorpher has fewer parameters than our Main variant. The Light variant contains 6.19 million parameters, corresponding to a 74.3\% reduction relative to the Main variant. Its parameter count is also lower than those of the evaluated Mamba-based methods, although it remains higher than that of CNN-based baselines. On the ACDC dataset, methods based on Mamba and CNN architectures generally exhibit lower inference times, approximately 0.02 seconds. The Main and Light variants of our proposed model require 0.11 and 0.06 seconds, respectively, placing them between these methods and Transformer-based approaches in terms of inference time. Both variants also achieve lower inference times than traditional iterative registration methods (see Table~1). On the M\&Ms dataset, the Main and Light variants require 0.75 and 0.38 seconds per case, respectively. Although both variants are slower than the fastest learning-based baselines, they remain faster than FractMorph and the traditional registration methods. Notably, the Light variant reduces inference time by approximately 49\% relative to the Main variant.

\subsection{Ablation Study}
We conducted ablation experiments to investigate the contributions of the main components and design choices of the proposed framework. Specifically, we evaluated the effect of temporal context length by testing different values of \(T\) for both the Main and Light variants. We then examined the contribution of Delta Encoding and assessed the effect of removing the BTMF module from the Main model. Finally, we investigated the effect of token ordering within BTMF by comparing the Spatial-First and Temporal-First strategies. These experiments provide an assessment of the effects of temporal context length, Delta Encoding, the BTMF module, and token ordering within BTMF on the registration performance of TAMCAR-Morph.

\begin{figure*}[!t]
    \centering
    \includegraphics[width=\textwidth]{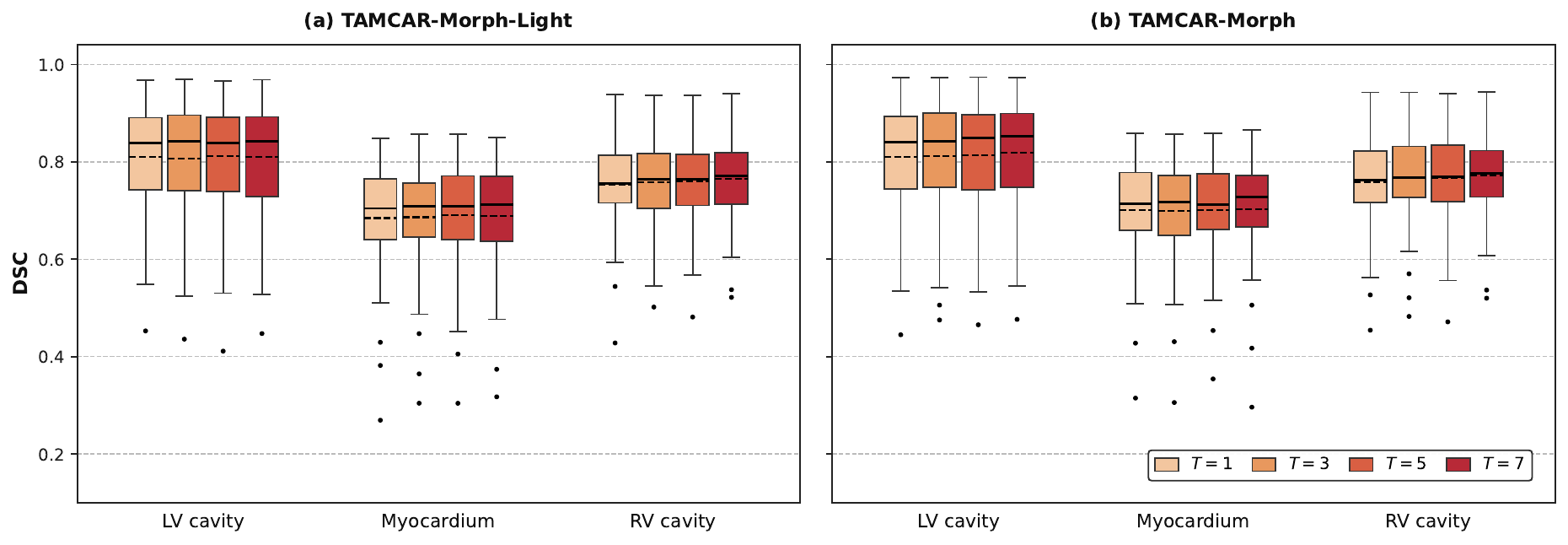}
    \captionsetup{justification=centering}
    \caption{Boxplots of DSC values for the left ventricular cavity, myocardium, and right ventricular cavity on the ACDC dataset for temporal context lengths of $T = 1, 3, 5,$ and $7$. Panels (a) and (b) show the results for TAMCAR-Morph-Light and TAMCAR-Morph, respectively.}
    \label{fig:ablation_t_boxplot}
\end{figure*}

\subsubsection{Temporal Context Length}

We evaluated both variants across different values of $T$ to examine the effect of temporal context length on registration performance. Specifically, $T$ was set to 1, 3, 5, and 7, and the results obtained under these settings are reported in Table~5. For the Main variant, increasing $T$ consistently improved the DSC, rising from 75.65\% at $T=1$ to 75.91\%, 76.03\%, and 76.47\% at $T=3$, 5, and 7, respectively. Among the evaluated settings, $T=7$ therefore yielded the highest DSC for the Main variant. Deformation regularity also improved at $T=7$, with the percentage of non-positive Jacobian determinants decreasing from 0.11\% to 0.07\% and the standard deviation of the Jacobian determinant decreasing from 0.20 at $T=1$ to 0.19 at $T=7$. These results indicate that extending the temporal context up to $T=7$ improved registration accuracy while also producing more regular deformation fields in the Main variant. A similar pattern was observed for the Light variant. The DSC increased from 74.93\% at $T=1$ to 75.06\%, 75.35\%, and 75.45\% at $T=3$, 5, and 7, respectively. The deformation regularity metrics also improved at $T=7$, with the percentage of non-positive Jacobian determinants decreasing from 0.07\% to 0.04\% and the standard deviation of the Jacobian determinant decreasing from 0.19 to 0.17. Similar to the Main variant, $T=7$ achieved the best overall performance for the Light variant. The corresponding DSC distributions across the three cardiac structures for both variants are illustrated in Fig.~8.

\subsubsection{Delta Encoding}

To evaluate the effect of Delta Encoding, we compared the main model with and without this component, as reported in Table~6. Incorporating Delta increased the DSC from 75.69\% to 76.47\%. The percentage of non-positive Jacobian determinants increased from 0.05\% to 0.07\%, while the standard deviation of the Jacobian determinant remained approximately unchanged at 0.19. These results indicate that incorporating Delta Encoding improves registration accuracy, achieving a higher DSC while maintaining comparable deformation regularity.

\subsubsection{BTMF Module}
To assess the contribution of BTMF, we removed this module from the main model and report the results in Table~6. Removing BTMF reduced the DSC from 76.47\% to 75.12\%, while decreasing the percentage of non-positive Jacobian determinants from 0.07\% to 0.05\% and leaving the standard deviation of the Jacobian determinant approximately unchanged at 0.19. Overall, incorporating BTMF improves registration accuracy at the cost of only a slight increase in the percentage of non-positive Jacobian determinants.

\subsubsection{Token Ordering in BTMF Module}
The impact of token ordering for features extracted from the deepest encoder level before being processed by the BTMF module was investigated by comparing the Spatial-First and Temporal-First strategies, as reported in Table~6. Compared with Spatial-First, Temporal-First increased the DSC from 75.68\% to 76.47\%. Meanwhile, the percentage of non-positive Jacobian determinants and the standard deviation of the Jacobian determinant remained unchanged at 0.07\% and 0.19, respectively, for both strategies. These results indicate that Temporal-First achieves better registration performance, while the deformation regularity measures remain comparable between the two strategies.

\section{Discussion}

In this study, TAMCAR-Morph was developed to advance 3D deformable cardiac MRI registration by jointly modeling spatial and temporal dependencies. Existing registration frameworks often rely on pairwise image information without explicitly incorporating temporal context from neighboring cardiac volumes. Moreover, conventional CNN-based approaches have limited capability in capturing long-range dependencies due to their restricted receptive fields, while Transformer-based models introduce quadratic computational complexity in the sequence length through global self-attention, limiting their scalability for 3D volumes. To address these challenges, we employ a Mamba-based spatial encoder to capture long-range feature dependencies using Mamba operations with computational complexity that scales linearly with the corresponding input sequence length, and introduce the BTMF module to incorporate temporal context from neighboring cardiac volumes. These components enable efficient spatial representation learning and temporal information modeling, supporting more effective deformation estimation between cardiac phases. On the ACDC dataset, both variants of TAMCAR-Morph achieved higher DSC values than the competing baseline methods, with the Main variant attaining the highest score. On the M\&Ms dataset, TAMCAR-Morph and TAMCAR-Morph-Light ranked first and second, respectively, in both DSC and HD95. The consistent performance across the two datasets provides evidence of the generalizability of the proposed framework across different cardiac MRI datasets.

Regarding model capacity, the performance gain associated with the Main variant differs across datasets. On ACDC, the Main variant achieves a DSC that is 1.02 percentage points higher than the Light variant (see Table~1). On the M\&Ms dataset, however, the corresponding difference is considerably smaller, amounting to only 0.06 percentage points (see Table~2). These observations suggest that the performance advantage of TAMCAR-Morph cannot be explained solely by increased model capacity and that the architectural design plays an important role in achieving the observed improvements.

\begin{table*}[t]
\centering
\textbf{TABLE 6}\\
\captionsetup{justification=centering}
\caption*{Ablation study on the effect of BTMF, Delta, and token ordering on the ACDC dataset for the Main variant. Values are reported as mean $\pm$ standard deviation.}
\label{tab:ablation_delta}
\vspace{2mm}

\small
\setlength{\tabcolsep}{3pt}
\renewcommand{\arraystretch}{1.05}

\begin{tabular}{ccccccc}
\toprule
BTMF
& Delta
& Token Ordering
& DSC (\%) $\uparrow$
& HD95 (mm) $\downarrow$
& $\%|J_{\phi}| \leq 0$ $\downarrow$
& $\mathrm{STD}(|J_{\phi}|)$ $\downarrow$ \\
\midrule

$\times$
& $\checkmark$
& N/A
& 75.12 $\pm$ 8.25
& 8.14 $\pm$ 2.80
& \textbf{0.05 $\pm$ 0.04}
& \textbf{0.19 $\pm$ 0.02} \\

$\checkmark$
& $\times$
& Temporal-First
& \underline{75.69 $\pm$ 8.28}
& \underline{8.09 $\pm$ 3.01}
& \underline{0.05 $\pm$ 0.04}
& 0.19 $\pm$ 0.03 \\

$\checkmark$
& $\checkmark$
& Spatial-First
& 75.68 $\pm$ 8.15
& 8.21 $\pm$ 2.96
& 0.07 $\pm$ 0.06
& \underline{0.19 $\pm$ 0.02} \\

$\checkmark$
& $\checkmark$
& Temporal-First
& \textbf{76.47 $\pm$ 7.76}
& \textbf{7.88 $\pm$ 2.75}
& 0.07 $\pm$ 0.05
& 0.19 $\pm$ 0.03 \\

\bottomrule
\end{tabular}

\vspace{1mm}
\begin{minipage}{0.95\textwidth}
\end{minipage}

\end{table*}

The removal of the BTMF module reduced the DSC by 1.35 percentage points (see Table~6), highlighting its contribution to the registration performance of the proposed model. This reduction suggests that enriching the deep spatial features extracted by the encoder with temporal information from consecutive volumes, rather than relying solely on features extracted independently from each volume, can contribute to more accurate deformation field estimation. By modeling temporal dependencies between corresponding spatial features across consecutive volumes, BTMF enables the registration process to exploit complementary information from the cardiac cycle. This information may support a more effective representation of cardiac structures and more accurate deformation estimation between the ED and ES phases.

The results suggest that the improved performance of TAMCAR-Morph cannot be attributed solely to the use of a larger number of input volumes. In the temporal context ablation (see Table~5), the Main variant achieved a DSC of 75.65\% even at $T=1$, which is still higher than the best result obtained by previous methods, which achieved 75.15\% (see Table~1). This demonstrates that the proposed architecture maintains strong registration performance even without additional temporal volumes. Nevertheless, the ablation experiments on $T$ further support the effectiveness of modeling temporal dependencies across neighboring cardiac volumes. Increasing the temporal context from $T=1$ to $T=7$ improved the DSC for both the Main and Light variants, from 75.65\% to 76.47\% and from 74.93\% to 75.45\%, respectively. These improvements suggest that incorporating neighboring cardiac volumes provides additional contextual information that can assist deformation estimation between cardiac phases.

The comparison between the two token ordering strategies showed that Temporal-First improved registration performance over Spatial-First, yielding a gain of 0.79 percentage points in DSC (see Table~6). This difference may be interpreted in light of the encoder's role in extracting spatial features. Since the spatial features provided to BTMF have already been extracted by the encoder, prioritizing spatial token ordering again may not necessarily provide additional complementary information for improving registration. In contrast, by placing features associated with corresponding spatial locations across consecutive volumes next to one another in the input sequence of the Mamba blocks, Temporal-First may facilitate more effective modeling of temporal dependencies. This interpretation is consistent with the better registration performance achieved by Temporal-First, while the deformation regularity measures were similar for the two strategies.

The ablation study on Delta Encoding provides further evidence for the contribution of the proposed feature representation. Incorporating Delta Encoding increased the DSC from 75.69\% to 76.47\%. In contrast, the percentage of non-positive Jacobian determinants increased from 0.05\% to 0.07\%, while the standard deviation of the Jacobian determinant remained approximately unchanged at 0.19 (see Table~6). Therefore, the primary effect of Delta Encoding in this experiment is observed in registration accuracy rather than deformation regularity. Providing the normalized difference between the temporally contextualized ED and ES representations offers complementary information for deformation estimation and improves the registration performance.

From the perspective of statistical significance, the differences between TAMCAR-Morph and FractMorph were not statistically significant for HD95 on ACDC and DSC on M\&Ms. Nevertheless, the proposed method requires fewer parameters and achieves shorter inference time. Moreover, TAMCAR-Morph demonstrates statistically significant improvements over FractMorph in DSC on ACDC and HD95 on M\&Ms (see Table~3).

In summary, the ablation findings highlight the contributions of the main components of TAMCAR-Morph to registration performance. The improvements associated with the BTMF module demonstrate the value of incorporating temporal information from neighboring cardiac volumes, while the superior performance of the Temporal-First strategy suggests that token ordering can influence the effectiveness of temporal dependency modeling. In addition, the consistent gains obtained by increasing the temporal context length and incorporating Delta Encoding further support the role of temporal information and complementary feature representations in deformation estimation. Together, these findings support the effectiveness of the proposed framework in 3D cardiac MRI registration.

\section{Conclusion}

In this study, TAMCAR-Morph was introduced as a novel framework for 3D deformable cardiac MRI registration by integrating efficient spatial feature modeling with temporal context aggregation. The proposed framework employs a Mamba-based spatial encoder and the BTMF module to exploit long-range spatial dependencies and temporal information from neighboring cardiac volumes, respectively. Experimental results on the ACDC and M\&Ms cardiac MRI datasets demonstrated that TAMCAR-Morph achieves superior registration accuracy compared with the evaluated baseline methods. The ablation studies further confirmed the contribution of the BTMF module and Delta Encoding, while also demonstrating the influence of temporal context length and token ordering on the observed performance improvements. Moreover, the Light variant, TAMCAR-Morph-Light, achieved competitive performance with a substantially reduced parameter count compared with the Main variant, demonstrating the efficiency of the proposed framework for scenarios with limited computational resources. Future work will explore the extension of the proposed framework to multimodal cardiac registration scenarios and the integration of complementary imaging information to evaluate its potential in diverse cardiac imaging settings.

\section*{CRediT authorship contribution statement}
\textbf{Milad Saberian:} Conceptualization, Data curation, Formal analysis, Methodology, Software, Visualization, Writing -- original draft.
\textbf{Pedram Yazdipoor:} Conceptualization, Data curation, Formal analysis, Methodology, Software, Visualization, Writing -- original draft.
\textbf{Shayan Kebriti:} Data curation, Formal analysis, Methodology, Software, Visualization, Validation, Writing - original draft.
\textbf{Shahabedin Nabavi:} Methodology, Project administration, Supervision, Validation, Writing -- review \& editing.
\textbf{Ali Gooya:} Supervision, Writing -- review \& editing.

\section*{Code availability}
\url{https://github.com/miladsaberian/TAMCAR-Morph}.

\section*{Funding}
This research did not receive any specific grant from funding agencies in the public, commercial, or not-for-profit sectors.

\section*{Ethics statement}
This study used only publicly available, fully anonymized datasets: the ACDC dataset (\url{https://www.creatis.insa-lyon.fr/Challenge/acdc/}) and the M\&Ms dataset (\url{https://www.ub.edu/mnms/}). These datasets were released by their original investigators for research use, with ethical approval from the participating clinical centers and informed consent from the participants, as reported in their respective publications. Since this research involved no new human or animal data collection, additional ethical approval was not required.

\section*{Declaration of competing interest}
The authors declare that they have no known competing financial interests or
personal relationships that could have appeared to influence the work reported in this paper.

\section*{Data Availability}
The data used in this study are publicly available.

\bibliographystyle{elsarticle-harv}
\bibliography{refs}

\end{document}